\documentclass[11pt]{article}
\usepackage{silence}
\pdfoutput=1
\usepackage{jcapmod}

\usepackage{enumitem}

\usepackage[T1]{fontenc}
\usepackage{lmodern}
\usepackage{amsmath,amssymb,amsfonts}
\usepackage{bm}
\usepackage{slashed}
\usepackage{graphicx}
\usepackage{array,booktabs,tabularx}
\usepackage{xcolor}
\usepackage{hyperref}
\usepackage{orcidlink}
\usepackage[scr=boondoxo]{mathalpha}
\usepackage[normalem]{ulem}
\usepackage{comment}

\hypersetup{colorlinks,
  linkcolor=blue!60!black,
  citecolor=blue!50!black,
  urlcolor=cyan!60!black}
\usepackage{cleveref}
\crefname{section}{Sec.}{Secs.}           
\Crefname{section}{Sec.}{Secs.}
\crefname{subsection}{Sec.}{Secs.}        
\Crefname{subsection}{Sec.}{Secs.}
\crefname{subsubsection}{Sec.}{Secs.}     
\Crefname{subsubsection}{Sec.}{Secs.}
\crefname{figure}{Fig.}{Figs.}            
\Crefname{figure}{Fig.}{Figs.}
\crefname{equation}{Eq.}{Eqs.}
\Crefname{equation}{Eq.}{Eqs.}
\crefname{appendix}{App.}{Apps.}
\Crefname{appendix}{App.}{Apps/}
\crefname{table}{Tab.}{Tabs.}
\Crefname{table}{Tab.}{Tabs.}
\crefname{figure}{Fig.}{Figs.}
\Crefname{figure}{Fig.}{Figs.}

\allowdisplaybreaks[1]
\numberwithin{equation}{section}

\newcommand{\MP}{M_{\rm Pl}}          
\newcommand{\dd}{\mathrm{d}}          
\newcommand{\ii}{\mathrm{i}}

\newcommand{\cD}{\mathcal{D}}          
\newcommand{\cM}{\mathcal{M}}         
\newcommand{\cN}{\mathcal{N}}

\newcommand{\1}{\mathbf{1}}
\newcommand{\diag}{\operatorname{diag}}
\newcommand{\Ree}{\operatorname{Re}}
\newcommand{\IIm}{\operatorname{Im}}
\newcommand{\Tr}{\operatorname{Tr}}

\newcommand{\mgrav}{m_{3/2}}          
\newcommand{\TRH}{T_{\rm RH}}          
\newcommand{\He}{H_{\rm e}}

\definecolor{darkgreen}{RGB}{0,100,0}

\begin{document}

\title{Cosmological gravitational particle production in supergravity}

\author[a,b]{Edward W. Kolb,\orcidlink{0000-0002-7148-4052}}
\author[c]{Andrew J. Long,\orcidlink{0000-0003-0985-5809}}
\author[d]{Evan McDonough,\orcidlink{0000-0002-2130-3903}}
\author[a]{\\Sarunas Verner,\orcidlink{0000-0003-4870-0826}}
\author[a]{Jingyuan Wang\orcidlink{0009-0008-2231-9393}}

\affiliation[a]{Kavli Institute for Cosmological Physics, The University of Chicago, 5640 South Ellis Avenue, Chicago, IL 60637, U.S.A.}
\affiliation[b]{Enrico Fermi Institute, The University of Chicago, 5640 South Ellis Avenue, Chicago, IL 60637, U.S.A.}
\affiliation[c]{Department of Physics and Astronomy, Rice University, 6100 Main St., Houston, TX 77005, U.S.A.}
\affiliation[d]{Department of Physics, University of Winnipeg, Winnipeg MB, R3B 2E9, Canada}

\emailAdd{Rocky.Kolb@uchicago.edu}
\emailAdd{andrewjlong@rice.edu}
\emailAdd{e.mcdonough@uwinnipeg.ca}
\emailAdd{verner@uchicago.edu}
\emailAdd{jywang7@uchicago.edu}

\abstract{
We develop the formalism for cosmological gravitational particle production (CGPP) in $\cN=1$ supergravity with $N$ chiral multiplets, a general K\"ahler potential, and a general superpotential.  We provide a general form of the mode equations for the spin-$0, 1/2$, and $3/2$ particles. We illustrate this calculation using three models of supergravity with a quadratic inflaton potential: in the first model the supersymmetry-breaking field is strongly stabilized, in the second it is weakly stabilized, and in the third the inflaton itself breaks supersymmetry.  We are especially interested in the production of light spin-$\frac32$ gravitinos having $m < H_\mathrm{inf}$. It has been shown that a spin-$\frac32$ Rarita-Schwinger field can have a sound speed $c_s = 0$ momentarily after inflation, and thus CGPP leads to a spectrum of longitudinally polarized particles that rises without bound (if back reaction is neglected).  This ``catastrophic production'' occurs in certain theories of supergravity (with constrained and nilpotent chiral superfields) that decouple the longitudinal gravitino from the spin-$\frac12$ matter fermions, and it has been argued that the longitudinal gravitino's mixing with matter fermions will inhibit the catastrophic production. Here we demonstrate that the mixing exactly compensates $c_s<1$, for any number of multiplets and any K\"ahler metric, implying that the gravitino's high-momentum modes propagate at the speed of light even where $c_s$ is small.  Instead, a small $c_s$ indicates strong mixing with the matter fermions, and the catastrophe is avoided.  Gravitino production can nevertheless be large.   When the inflaton or an oscillating stabilizer can decay into gravitinos, the spectra grow with momentum until the oscillating field has decayed, through reheating or through these decays. We discuss its implications for gravitino dark matter and late decays.  
}


\maketitle

\setcounter{page}{1} 

\newpage

\section{Introduction}
\label{sec:intro}
In supergravity, which is a gauge theory of local supersymmetry, the spin-2 graviton has a supersymmetric spin-3/2 partner known as the gravitino~\cite{Freedman:1976xh,Deser:1976eh}. When supersymmetry is spontaneously broken, the gravitino eats the goldstino and becomes massive~\cite{Deser:1977uq, Cremmer:1978hn, Cremmer:1982en}. If supersymmetry is a fundamental symmetry realized in nature, inflation should be part of supergravity, with the inflaton being part of a chiral multiplet~\cite{Nanopoulos:1982bv, Lyth:1998xn, Yamaguchi:2011kg}. Then supersymmetry is also broken by the energy density and the time dependence of the inflationary background~\cite{Kallosh:1999jj, Giudice:1999yt, Kallosh:2000ve}, and eventually the evolving background produces gravitinos.


Gravitinos couple to matter with Planck-suppressed strength, so gravitinos produced in the early Universe are long lived. Unstable gravitinos typically decay during or after big bang nucleosynthesis (BBN) altering the light element abundances~\cite{Ellis:1984er, Cyburt:2002uv, Kawasaki:2008qe, Cyburt:2009pg} or contributing to baryogenesis~\cite{Cline:1990bw,Scherrer:1991yu,Krauss:2013dia}, while stable ones contribute to the dark matter. Since the thermal yield grows with the reheating temperature, these constraints bound the reheating temperature~\cite{Weinberg:1982zq,Ellis:1982yb, Nanopoulos:1983up, Khlopov:1984pf,Ellis:1984eq,Kawasaki:1994af,Bolz:2000fu,Pradler:2006qh,Rychkov:2007uq,Ellis:2015jpg,Eberl:2020fml}. Gravitinos are also produced nonthermally, for example in decays of the inflaton and moduli~\cite{Endo:2006zj,Nakamura:2006uc,Kawasaki:2006gs,Endo:2007ih}, by gravitational scattering of the inflaton condensate~\cite{Kaneta:2023uwi}, and directly by the time-dependent background of inflation and reheating~\cite{Kallosh:1999jj,Giudice:1999yt, Giudice:1999am,Lemoine:1999sc,Kallosh:2000ve,Bastero-Gil:2000lgf, Nilles:2001ry, Nilles:2001fg,Nilles:2001my,Ema:2016oxl,Hasegawa:2017hgd,Hasegawa:2017nks,Casagrande:2023fjk}. These channels can exceed thermal production~\cite{Giudice:1999yt,Kallosh:1999jj}, so lowering the reheating temperature need not solve the gravitino problem. For a heavy gravitino they can instead supply the dark matter~\cite{Dudas:2017rpa, Dudas:2017kfz, Garcia:2017tuj,Garcia:2020hyo,Kaneta:2023uwi}.

Cosmological gravitational particle production (CGPP) is the creation of particles from the vacuum by the expansion of the Universe~\cite{Parker:1968mv,Parker:1969au,Parker:1971pt, Birrell:1982ix,Parker:2009uva}. It requires no additional coupling to the inflaton or to the Standard Model, and it can produce particles far heavier than the reheating temperature.\footnote{See Ref.~\cite{Kolb:2023ydq} for a detailed review of CGPP and the resulting spectra for particles of spin $0$ to $2$.} For superheavy particles, CGPP is a minimal origin of dark matter~\cite{Chung:1998zb,Chung:1998ua,Kuzmin:1998uv, Kolb:1998ki, Chung:2001cb,Chung:2011ck,Chung:2018ayg,Herring:2020cah,Ling:2021zlj,Racco:2024aac,Verner:2024agh, Garcia:2023qab}, with strong isocurvature constraints~\cite{Chung:2004nh,Garcia:2023awt}. Production continues while the inflaton oscillates, where it can also be described as graviton-mediated annihilation~\cite{Ema:2018ucl,Ema:2019yrd,Mambrini:2021zpp,Haque:2021mab,Clery:2021bwz,Clery:2022wib,Basso:2022tpd,Verner:2025ise}, and the Bogoliubov and Boltzmann treatments of this stage have been compared~\cite{Kaneta:2022gug,Chakraborty:2025zgx}. In multifield inflation, the turning of the trajectory and the curvature of field space modify the spectra~\cite{Watanabe:2015eia, Kolb:2022eyn,Kolb:2026multifield}. Spin-$\frac32$ production has been studied both in supergravity, for the gravitino~\cite{Kallosh:1999jj,Nilles:2001fg, Kolb:2021xfn, Kolb:2021nob,Dudas:2021njv}, and without supergravity, for a free massive spin-$\frac32$ field, the raritron~\cite{Kaneta:2023uwi,Kolb:2025raritron}. Early computations of gravitino production during preheating relied on fermion mode functions for transverse helicities~\cite{Maroto:1999ch} and high-energy goldstino equivalence for longitudinal helicities~\cite{Maroto:1999vd}. 


The severity of the gravitino problem depends on the gravitino mass, $\mgrav\simeq F/(\sqrt3\,\MP)$, and is thus set by supersymmetry breaking. Gravitinos can be overproduced by scattering in the thermal plasma or by
the oscillating inflaton background during
preheating~\cite{Khlopov:1984pf,Ellis:1984eq,Kallosh:1999jj}. For example, in gauge mediation, the light gravitino is usually the lightest superpartner and is stable, with an abundance proportional to $\TRH/\mgrav$~\cite{Bolz:2000fu,Pradler:2006qh}. If its mass is in the $0.1$--$10\,$TeV range, the gravitino decays during or after BBN which results in very stringent constraints~\cite{Kawasaki:2008qe,Cyburt:2009pg}. However, high-scale supersymmetry, favored by the null LHC searches and the Higgs mass~\cite{Giudice:2011cg,Arvanitaki:2012ps}, relaxes these bounds. For $\mgrav\gtrsim10$--$100\,$TeV, the gravitino decay occurs prior to the BBN, and near the EeV scale it can be stable dark matter~\cite{Dudas:2017rpa,Dudas:2017kfz,Garcia:2017tuj,Garcia:2020hyo}. Inflaton decays also produce significantly more gravitinos when they are light, because the longitudinal mode couples like the goldstino with strength~$\propto1/\mgrav$~\cite{Kawasaki:2006gs,Endo:2007ih}. The sound speed $c_s$ depends on the same mass. If the inflaton has no F-term, $c_s$ vanishes after inflation when $H\gtrsim\mgrav$ at a zero crossing, so catastrophic production could affect gravitinos lighter than the Hubble rate at the end of inflation.

In supergravity, the helicity-$\frac12$ gravitino is the delicate part. Its sound speed $c_s = 1$ in the vacuum, but it can be smaller in a time-dependent background~\cite{Benakli:2014bpa,Kahn:2015mla,Hasegawa:2017hgd}. In case of a single chiral multiplet at the energy scale of inflation, the only matter fermion is eaten by the gravitino, and $c_s=1$ identically~\cite{Kallosh:1999jj,Giudice:1999yt}, so a reduced sound speed requires at least two multiplets. Most supergravity models of inflation have them, since the inflaton is accompanied by a field that breaks supersymmetry in the vacuum or stabilizes the inflationary direction. A nilpotent supersymmetry-breaking multiplet removes the sgoldstino~\cite{Rocek:1978nb,Komargodski:2009rz, Ferrara:2014kva, Dalianis:2017okk}, and an orthogonal constraint on the inflaton multiplet removes the inflatino~\cite{Ferrara:2015tyn,Carrasco:2015iij, Bonnefoy:2022rcw}. With both constraints and no additional matter multiplets, the longitudinal gravitino is the only helicity-$\frac12$ fermion, and where $c_s$ vanishes its modes of arbitrarily high momentum become nonadiabatic. Its production can then become catastrophic, with a spectrum that grows without bound in the ultraviolet~\cite{Hasegawa:2017hgd, Kolb:2021xfn}. This motivated the gravitino swampland conjecture~\cite{Kolb:2021nob}. With unconstrained multiplets the longitudinal gravitino mixes with the matter fermions, which removes the catastrophic production in the models of Refs.~\cite{Dudas:2021njv,Antoniadis:2021jtg}. Reference~\cite{Dudas:2021njv} also argued that a vanishing $c_s$ is model dependent, and Ref.~\cite{Terada:2021rtp} avoided it in a minimal model with a cubic nilpotent superfield. A rising high-momentum spectrum need not originate from a vanishing $c_s$: for a free Rarita--Schwinger field~\cite{Rarita:1941mf}, a time-dependent mass can produce such a rising spectrum even when $c_s=1$~\cite{Kolb:2025raritron}.


We examine what gravitino--matter mixing implies for particle production, and when the sound speed of the longitudinal gravitino becomes small. Our framework applies to $\cN=1$ supergravity with $N$ chiral multiplets and a general K\"ahler metric. We reduce the quadratic fermion action to the transverse gravitino, the longitudinal gravitino and the $N-1$ uneaten matter fermions, and combine them with the scalar fluctuations in the Bogoliubov formalism~\cite{Nilles:2001fg, Kolb:2023ydq}. Each mode is evolved from deep inside the horizon during inflation through the inflaton oscillations, so production during and after inflation follows from one calculation, without assuming perturbative rates. We study three models of quadratic inflation with two chiral multiplets, the inflaton multiplet and a stabilizer multiplet that breaks supersymmetry. In Models~I and~II the inflaton potential comes from its K\"ahler coupling to the stabilizer~\cite{McDonough:2016der,Kallosh:2017wnt,Kolb:2021xfn,Dudas:2021njv}, which is strongly stabilized in Model~I and weakly stabilized in Model~II. In Model~III the potential comes from the superpotential, and the inflaton F-term also breaks supersymmetry~\cite{Dudas:2016eej,Dudas:2021njv}.\footnote{Quadratic inflation is excluded by the bound on the tensor-to-scalar ratio~\cite{Planck:2018jri,BICEP:2021xfz}. We use it because it gives the simplest background, and the production after inflation is set mainly by the oscillations about a quadratic minimum, which other models share. For example, Refs.~\cite{Kallosh:2014xwa,Kallosh:2025ijd} provide a model of inflation that features a quadratic minimum and can reproduce any value of $n_s$, $A_s$, and $r$.}

For any $N$ and any positive-definite K\"ahler metric, the gradient matrix of the coupled helicity-$\frac12$ system is unitary, so all characteristic speeds equal one, and a small $c_s$ is compensated exactly by mixing with the uneaten fermions. Model~I is the limit $\Lambda\to0$ of the quartic stabilization, which removes the stabilizer scalar but keeps this mixing. For a light gravitino, $c_s$ vanishes there during the first inflaton oscillations, and the spectra show no catastrophic growth. Removing the mixing, as an orthogonal constraint  on the inflaton multiplet would, gives a spectrum that grows in the ultraviolet~\cite{Kolb:2021xfn,Dudas:2021njv}. In Model~II the stabilizer responds to the inflaton and lifts the minima of $c_s$. In Model~III, where the inflaton F-term vanishes linearly at the minimum, $c_s$ dips only near $H\simeq\mgrav$.  With mixing, even where $c_s$ vanishes, the spectra grow at high momentum only through perturbative decays of the oscillating fields. These decays can still give a large gravitino yield. The inflaton decays into a longitudinal gravitino and a matter fermion when this channel is kinematically open, as in other inflaton decays into gravitinos~\cite{Kawasaki:2006gs, Endo:2007ih,Hasegawa:2017nks}.

A stabilizer left oscillating after inflation, as in the Polonyi problem~\cite{Coughlan:1983ci,Ellis:1986zt}, decays into gravitinos as moduli do~\cite{Endo:2006zj,Nakamura:2006uc}. Both decays continue until the oscillating field has decayed, so the final gravitino abundance depends on the reheating history. When the superpotential depends on the inflaton, the mass of the matter fermion can change sign between inflation and the vacuum, and its long-wavelength modes are then fully occupied, $n_k\simeq1$, the maximum allowed by Pauli exclusion.

Our main results are the following: 
\begin{itemize}
    \item We extend the CGPP framework to the scalar sector of supergravity with $N$ chiral multiplets, a general K\"ahler metric, a general superpotential, without vector multiplets. 
    \item The sound speed $c_s$ describes the longitudinal gravitino taken alone. Its mixing with the matter fermions makes up the difference, $c_s^2+\Delta^2=1$ where $\Delta^2$ characterizes the misalignment between kinetic and F-term breaking defined in \Cref{eq:sh-wedge} for any number of multiplets and any K\"ahler metric, so high-momentum modes always propagate at the speed of light and a small $c_s$ means strong mixing.
    \item  A vanishing $c_s$ would lead to catastrophic production if the mixing were erroneously neglected. For example in Model~I, $c_s$ vanishes after inflation, but the spectra show no catastrophic growth, because of the mixing. If the mixing is set to zero by hand, the catastrophe appears, and the spectra are found to rise as $p^2$ at high momentum.
    In the case of models without an inflatino, such as those utilizing orthogonal constrained superfields, there is no mixing, and the catastrophe cannot be avoided.
    \item  Due to the mixing, the spectra grow at high momentum as $p^{3/2}$ through decays of the oscillating fields.  The UV cutoff is controlled by the physics of reheating, and the final gravitino abundance depends on the reheating history. 
    \item The transverse gravitino's relic abundance is subdominant to other species in all three models we study. Most of the produced fermions are longitudinal gravitinos and matter fermions, and the open decay and annihilation channels determine which gravitino helicity the matter fermion follows.
\end{itemize}

In the models that we consider here, the gravitino is stable. In Models I and II, it is the lightest field: Model~I has $m_{\tilde\xi}\simeq\mgrav$, with the $O(\Lambda^2/\MP^2)$ correction of Eq.~(\ref{eq:model_I-fermion-masses}) making $\tilde\xi$ heavier, and in Model II $\tilde\xi$ and all scalars are heavier than the gravitino. In Model III, the matter fermion is lighter, and the velocity coupling in the last line of Eq.~(\ref{eq:fermionic-lagrangian}) allows $\psi_\mu\to\tilde\xi$ plus a $\Phi$ scalar. Eq.~(\ref{eq:ex2-masses}), however, gives $\mgrav=|m_{\tilde\xi}|+\min(m_{\Ree\Phi},m_{\IIm\Phi})$, so this decay sits exactly at threshold and has no phase space at this order. With the Standard Model included, the gravitino decays into Standard Model particles and their superpartners with a Planck-suppressed rate, or is stable if it is the lightest supersymmetric particle (LSP). These are the two cases discussed above, constrained by BBN and by the dark matter abundance. 

Section~\ref{sec:lagrangian} summarizes the supergravity framework and the fermion mode equations, and Sec.~\ref{sec:cgpp} discusses the CGPP framework for the coupled scalars and fermions of supergravity. Section~\ref{sec:examples} studies the three models, and Sec.~\ref{sec:conclusion} concludes. Appendix~\ref{app:reduction} derives the fermion mode equations from the quadratic supergravity action, and Appendix~\ref{app:scalars} gives the supergravity form of the scalar mass matrix.

\section{Supergravity framework}
\label{sec:sugra}
\label{sec:lagrangian}

We consider $\cN=1$ supergravity~\cite{Freedman:1976xh,Deser:1976eh} with $N$ chiral multiplets $(\Phi^I,\chi^I,F^I)$, $I=1,\ldots,N$, a general K\"ahler metric, and no vector multiplets~\cite{Cremmer:1978hn, Cremmer:1982wb, Cremmer:1982en, Bagger:1982ab,Wess:1992cp,Freedman:2012zz}. Section~\ref{subsec:fieldcontent} gives the field content and the scalar potential. Section~\ref{subsec:superhiggs-reduction} defines the quantities that describe supersymmetry breaking along a homogeneous trajectory, and \Cref{subsec:fermion-modes} lists the mode equations of the physical fermions, which are derived in App.~\ref{app:reduction}.

\subsection{Field content and scalar potential}
\label{subsec:fieldcontent}

\begin{figure}[ht!]
  \centering 
  \includegraphics[width=0.99\linewidth]{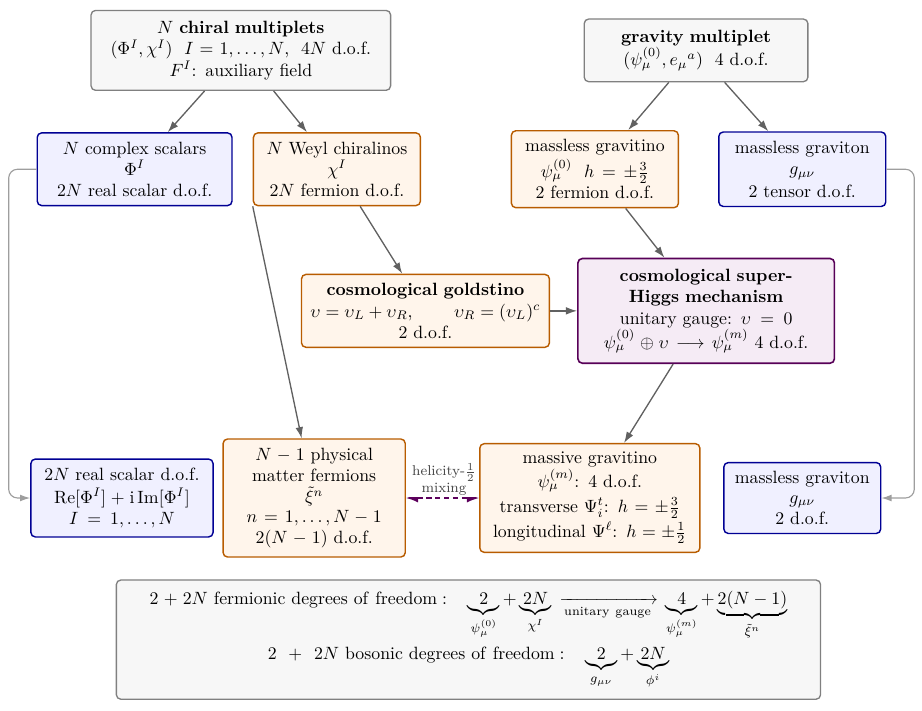}  
  \caption{On-shell super-Higgs degree-of-freedom bookkeeping for $N$ chiral multiplets. Unitary gauge removes the goldstino as an independent field and leaves $N-1$ uneaten matter fermions $\tilde{\xi}^n$, the chiralino combinations orthogonal to the goldstino. For $N=2$, the six fermion degrees of freedom are the helicity-$\frac32$ transverse gravitino and the coupled helicity-$\frac12$ system of the longitudinal gravitino and one matter fermion. The six bosonic degrees of freedom are the graviton and four real scalars: the inflaton along the trajectory, the isocurvature fluctuation orthogonal to it, and the two imaginary components, which are spectator fields.} 
  \label{fig:superHiggs}
\end{figure}

The gravity multiplet contains the graviton and the gravitino gauge field $\psi_\mu$. The $\Phi^I$ are complex scalars, the $\chi^I$ are Weyl chiralinos, and the $F^I$ are auxiliary fields (\Cref{fig:superHiggs}). We keep the reduced Planck mass $\MP$ explicit and use the metric signature $(+,-,-,-)$. Spinor and curvature conventions are summarized in App.~\ref{app:notation}.

The theory is characterized by a K\"ahler potential $K(\Phi,\bar\Phi)$ and a holomorphic superpotential $W(\Phi)$. After the auxiliary fields are eliminated, the scalar Lagrangian in the Einstein frame is
\begin{equation}
  e^{-1}\mathcal L_B
  =
  K_{I\bar J}\,
  \partial_\mu\Phi^I
  \partial^\mu\bar\Phi^{\bar J}
  -
  V(\Phi,\bar\Phi),
  \qquad e=\sqrt{-g}.
  \label{eq:bosonic-lagrangian}
\end{equation}
The K\"ahler metric $K_{I\bar J}=\partial_I\partial_{\bar J}K$, with inverse $K^{I\bar J}$, is assumed to be positive definite, and its connection is $\Gamma^I{}_{JK}=K^{I\bar L}\partial_JK_{K\bar L}$.  The gravitino mass function $m(\Phi,\bar\Phi)$ is given by 
\begin{equation}
  m=e^{K/(2\MP^2)}W/\MP^2,
  \label{eq:gravitino-mass}
\end{equation}
and the physical gravitino mass is $\mgrav=|m|$. The auxiliary fields and the scalar potential are~\cite{Cremmer:1982en,Wess:1992cp}
\begin{equation}
  F^I
  =
  -e^{K/(2\MP^2)}K^{I\bar J}D_{\bar J}\bar W,
  \qquad
  V
  =
  |F|^2-3\MP^2|m|^2,
  \qquad
  |F|^2\equiv K_{I\bar J}F^I\bar F^{\bar J},
  \label{eq:VF}
\end{equation}
where $D_IW=\partial_IW+K_IW/\MP^2$ where $K_I=\partial_IK$. The chiral fermion mass matrix, before the super-Higgs mechanism, is
\begin{equation}
  M^{(\chi)}_{IJ}
  =
  e^{K/(2\MP^2)}
  \left(
    \partial_ID_JW
    +
    \frac{K_I}{\MP^2}D_JW
    -
    \Gamma^K{}_{IJ}D_KW
  \right).
  \label{eq:chiral-mass}
\end{equation}
With $m_I\equiv(\partial_I+K_I/(2\MP^2))m$, so that $\MP^2m_I=-K_{I\bar J}\bar F^{\bar J}$, the gradient of the potential is
\begin{equation}
  \partial_IV
  =
  -M^{(\chi)}_{IJ}F^J
  +
  2\bar m\,K_{I\bar J}\bar F^{\bar J}.
  \label{eq:dV-identity}
\end{equation}
At a critical point with broken supersymmetry, $\partial_IV=0$ and $|F|^2>0$, so $M^{(\chi)}_{IJ}F^J =2\bar m\,K_{I\bar J}\bar F^{\bar J}$. This fixes how the fermion mass matrix acts on the goldstino direction, and we use it for the vacuum spectra in the examples.

\subsection{Supersymmetry breaking along the trajectory}
\label{subsec:superhiggs-reduction}
The background consists of homogeneous fields $\Phi^I(t)$ in a spatially flat FLRW spacetime, $\dd s^2=a^2(\eta)(\dd\eta^2-\dd\bm x^2)$. Dots denote derivatives with respect to cosmic time and primes with respect to conformal time $\eta$, with $\dd t=a\,\dd\eta$ and $H=a'/a^2$. The background equations are
\begin{align}
  \ddot\Phi^I+3H\dot\Phi^I
  &+\Gamma^I{}_{JK}\dot\Phi^J\dot\Phi^K
  +K^{I\bar J}\partial_{\bar J}V
  =0,
  \nonumber\\
  3\MP^2H^2
  &=
  |\dot\Phi|^2+V,
  \qquad
  \MP^2\dot H=-|\dot\Phi|^2,
  \label{eq:background-eom}
\end{align}
where $|\dot\Phi|^2\equiv K_{I\bar J}\dot\Phi^I\dot{\bar\Phi}^{\bar J}$. On such a background supersymmetry is broken by the F-terms and by the scalar velocities~\cite{Kallosh:1999jj,Kallosh:2000ve,Nilles:2001fg}. We define
\begin{align}
  \rho_{\rm SB}
  &\equiv
  |\dot\Phi|^2+|F|^2,
  \label{eq:sh-rhoSB}\\
  p_{\rm SB}
  &\equiv
  |\dot\Phi|^2-|F|^2,
  \label{eq:sh-pSB}\\
  \cD_tm
  &\equiv
  m_I\dot\Phi^I
  =
  -\MP^{-2}K_{I\bar J}\dot\Phi^I\bar F^{\bar J}.
  \label{eq:sh-pm}
\end{align}
The Friedmann equation gives $\rho_{\rm SB}=3\MP^2(H^2+\mgrav^2)$, which is positive whenever $H\neq0$, including at zeros of $\mgrav$. Wherever $\rho_{\rm SB}>0$, unitary gauge removes the goldstino. The physical fermions are then the gravitino, with helicities $\pm\frac32$ and $\pm\frac12$, and $N-1$ uneaten matter fermions.

The misalignment between kinetic and F-term breaking is measured by
\begin{equation}
  \Delta^2
  \equiv
  \frac{4}{\rho_{\rm SB}^2}
  \left[
    |\dot\Phi|^2|F|^2
    -
    \left|
      K_{I\bar J}\dot\Phi^I\bar F^{\bar J}
    \right|^2
  \right]
  =
  1-\frac{p_{\rm SB}^2+4\MP^4|\cD_tm|^2}{\rho_{\rm SB}^2},
  \qquad
  0\leq\Delta^2\leq1.
  \label{eq:sh-wedge}
\end{equation}
For $\rho_{\rm SB}>0$, $\Delta^2$ vanishes when either breaking contribution vanishes or the two directions are parallel. In particular, it vanishes identically for $N=1$. It sets the strength of the gradient mixing between the longitudinal gravitino and the matter fermions (see Sec.~\ref{subsec:physical-fermions}). 

From here on we assume $K(\Phi,\bar\Phi)=K(\bar\Phi,\Phi)$ and real coefficients in $W(\Phi)$. Real initial fields and velocities then remain real under the background evolution. Along these trajectories, $K_I$, $W$ and $D_IW$ are real, the composite K\"ahler connection vanishes, and $\cD_tm=\dot m$. The mass function $m$ is signed and may cross zero. The K\"ahler metric may be noncanonical and curved. All models below satisfy these assumptions.

\subsection{Fermion mode equations}
\label{subsec:fermion-modes}

In unitary gauge the physical fermions are the gravitino, with helicities $\pm\frac32$ and $\pm\frac12$, and the $N-1$ uneaten matter fermions. This section lists their mode equations. Appendix~\ref{app:reduction} derives them from the quadratic action and defines the spinor components $u_A$ and $u_B$. For comoving wavenumber $k=|\bm k|$ and each helicity, every field has two mode functions, $u_{A,k}$ and $u_{B,k}$. The helicity-$\frac32$ gravitino decouples at quadratic order, while the helicity-$\frac12$ gravitino and matter fermions form a coupled system.\footnote{The supergravity Lagrangian also contains four-fermion interactions~\cite{Freedman:2012zz}. Because they are quartic in the fermion fields, on a bosonic background they would not contribute to the quadratic action or to the mode equations that we discuss later in the paper. At quadratic order, they would enter only through the renormalized expectation values of fermion bilinears $\langle\bar\psi\psi\rangle$, which would shift the masses by $\delta m\sim\langle\bar\psi\psi\rangle/\MP^2$. With $\langle\bar\psi\psi\rangle\lesssim n$, where $n$ is the physical number density of the produced fermions, $\delta m/H\lesssim n/(H\MP^2)=(a^3n/a_{\rm e}^3H_{\rm e}^3)(H_{\rm e}/\MP)^2(H_{\rm e}/H)(a_{\rm e}/a)^3$, where the last factor is at most one after inflation. The relative shift is therefore at most the comoving yield times $(H_{\rm e}/\MP)^2$, which is negligible for the yields we obtain.}

\subsubsection{Transverse gravitino}
\label{subsec:transverse}
Both helicity-$\pm\frac32$ components of the gravitino obey
\begin{equation}
  \ii\frac{\dd}{\dd\eta}
  \begin{pmatrix}
    u_{A,k}^t\\
    u_{B,k}^t
  \end{pmatrix}
  =
  \begin{pmatrix}
    a\,m & k\\
    k & -a\,m
  \end{pmatrix}
  \begin{pmatrix}
    u_{A,k}^t\\
    u_{B,k}^t
  \end{pmatrix}.
  \label{eq:sh-transverse-modes}
\end{equation}
The transverse gravitino is thus a Majorana fermion with the signed comoving mass $a(\eta)\,m(\eta)$. It does not mix with the matter fermions on this background, and its gravitational particle production is driven by the time dependence of $am$.

\subsubsection{Longitudinal gravitino and matter fermions}
\label{subsec:physical-fermions}
The helicity-$\frac12$ sector contains $N$ fields: the longitudinal gravitino $\Psi^\ell$ and the $N-1$ uneaten fermions $\tilde\xi^n$. We collect their mode functions into the $N$-component vectors 
\begin{equation}
  U_{A}=\left(u_{A,k}^{\ell},u_{A,k}^{1},\ldots,u_{A,k}^{N-1}\right)^T,
  \qquad
  U_{B}=\left(u_{B,k}^{\ell},u_{B,k}^{1},\ldots,u_{B,k}^{N-1}\right)^T,
  \label{eq:half-UAB}
\end{equation}
with the longitudinal gravitino in the first slot and $\tilde\xi^n$ in slot $n+1$. Both helicities obey\footnote{Related treatments of gravitino production with several chiral multiplets are given in Refs.~\cite{Nilles:2001fg,Ema:2016oxl}.}
\begin{equation}
  \ii\frac{\dd}{\dd\eta}
  \begin{pmatrix}
    U_{A}\\
    U_{B}
  \end{pmatrix}
  =
  \begin{pmatrix}
    a\,\mathsf B&k\,\mathsf A^*\\
    k\,\mathsf A&-a\,\mathsf B^*
  \end{pmatrix}
  \begin{pmatrix}
    U_{A}\\
    U_{B}
  \end{pmatrix},
  \label{eq:half-modes}
\end{equation}
where $\mathsf A$ and $\mathsf B$ are $N\times N$ matrices. The matrix $\mathsf A$ is unitary and symmetric, $\mathsf B$ is Hermitian, and we construct both explicitly below. In our basis $\mathsf B$ is block diagonal, so the longitudinal gravitino couples to the matter fermions only through the gradient term, that is, through the first row of $\mathsf A$.

The first entries of $\mathsf A$ and $\mathsf B$ describe the longitudinal gravitino itself. They are $\mathsf B_{11}=m_\ell$ and $\mathsf A_{11}=-(A_1-\ii A_2)$, and keeping only them gives~\cite{Kallosh:1999jj,Giudice:1999yt,Kallosh:2000ve,Nilles:2001fg}\footnote{Ref.~\cite{Kolb:2025raritron} writes the off-diagonal entries as $c_sk$ and $c_s^*k$, with a complex sound speed. Here $-(A_1+\ii A_2)$ plays this role. Its modulus is the sound speed of \Cref{eq:sh-longitudinal-sound-speed}, while its phase depends on a time-dependent chiral rotation of $\Psi^\ell$, which also shifts $m_\ell$ (App.~\ref{subsec:superhiggs-reduction-app}).}
\begin{equation}
  \ii\frac{\dd}{\dd\eta}
  \begin{pmatrix}
    u_{A,k}^{\ell}\\
    u_{B,k}^{\ell}
  \end{pmatrix}
  =
  \begin{pmatrix}
    a\,m_\ell & -k(A_1+\ii A_2)\\
    -k(A_1-\ii A_2) & -a\,m_\ell
  \end{pmatrix}
  \begin{pmatrix}
    u_{A,k}^{\ell}\\
    u_{B,k}^{\ell}
  \end{pmatrix}
  ~~+~~\text{[mixing terms]},
  \label{eq:sh-longitudinal-modes}
\end{equation}
where
\begin{equation}
  A_1\equiv\frac{p_{\rm SB}}{\rho_{\rm SB}},
  \qquad
  A_2\equiv\frac{2\MP^2\dot m}{\rho_{\rm SB}},
  \qquad
  m_\ell
  \equiv
  \left(\frac12+\frac32A_1\right)m
  +\frac32HA_2.
  \label{eq:sh-longitudinal-coefficients}
\end{equation}
The longitudinal gravitino has positive norm wherever $\rho_{\rm SB}>0$, which by \Cref{subsec:superhiggs-reduction} holds whenever $H\neq0$. In a supersymmetry-breaking Minkowski vacuum, $A_1=-1$, $A_2=0$ and $m_\ell=-m$, and \Cref{eq:sh-longitudinal-modes} describes the helicity-$\pm\frac12$ states of a free gravitino of mass $\mgrav$.

The modulus of the gradient coefficient in \Cref{eq:sh-longitudinal-modes} is the sound speed of the longitudinal gravitino~\cite{Kallosh:1999jj,Giudice:1999yt,Benakli:2014bpa,Kolb:2021xfn},
\begin{equation}
  c_s^2
  \equiv
  A_1^2+A_2^2
  =
  1-\Delta^2,
  \qquad
  0\leq c_s^2\leq1.
  \label{eq:sh-longitudinal-sound-speed}
\end{equation}
where the second equality follows from the definitions \Cref{eq:sh-rhoSB,eq:sh-pSB,eq:sh-pm,eq:sh-wedge}. Unitarity of the first row of $\mathsf A$ gives\footnote{For a free Rarita--Schwinger field~\cite{Kolb:2025raritron}, the longitudinal mode obeys \Cref{eq:sh-longitudinal-modes} with the same $A_1$ and $A_2$ ( \Cref{eq:fm-A-fluid}), but there are no matter fermions. In this case, nothing then compensates the decrease of $c_s^2=A_1^2+A_2^2$ below one, and $c_s$ can now vanish and lead to catastrophic production.}
\begin{equation}
  c_s^2+\sum_{n=1}^{N-1}\left|\mathsf A_{1,n+1}\right|^2=1,
  \label{eq:sh-mixing-sum-rule}
\end{equation}
so $\sum_n|\mathsf A_{1,n+1}|^2=\Delta^2$. Whatever the longitudinal gravitino loses from its own gradient term reappears as gradient mixing with the matter fermions, and \Cref{eq:sh-longitudinal-modes} is exact only where $\Delta=0$. A small $c_s$ therefore means strong mixing. It does not mean slow propagation: because $\mathsf A$ is unitary, the gradient part of \Cref{eq:half-modes} squares to $k^2\1_{2N}$, and all characteristic speeds of the coupled system equal one.

\paragraph{Single chiral multiplet.}
For $N=1$ there is no uneaten fermion and $\mathsf A$ is a phase, so $c_s=|\mathsf A_{11}|=1$ and $\Delta=0$ wherever unitary gauge is defined. \Cref{eq:sh-longitudinal-modes} is then the complete helicity-$\frac12$ system~\cite{Kallosh:1999jj,Giudice:1999yt}. A small sound speed therefore requires $N\geq2$, where $c_s$ can become small or even vanish~\cite{Benakli:2014bpa,Kahn:2015mla,Hasegawa:2017hgd,Kolb:2021xfn,Dudas:2021njv}. 

\paragraph{Orthonormal frame.}
We rescale the chiral fermions and refer them to a real orthonormal frame,
\begin{equation}
  \chi_L^I
  =
  a^{-3/2}e_a{}^I\xi_L^a,
  \qquad
  K_{I\bar J}e_a{}^I\bar e_b{}^{\bar J}=\delta_{ab},
  \qquad
  \xi_R^a=(\xi_L^a)^c,
  \label{eq:sh-chiralino-rescaling}
\end{equation}
with frame indices $a,b=1,\ldots,N$. The factor $a^{-3/2}$ removes the FLRW spin connection. The frame is fixed by parallel transport,
\begin{equation}
  \dot e_a{}^I
  +\Gamma^I{}_{JK}\dot\Phi^Je_a{}^K=0,
  \label{eq:sh-frame-connection}
\end{equation}
which preserves orthonormality and removes the field-space connection from the fermion time derivative. On real trajectories the connection is real, so the frame stays real. The chiral kinetic and mass terms become
\begin{equation}
  \mathcal L_\chi
  =
  \frac12\bar\xi^a
  \left(
    \ii\gamma^0\partial_\eta-\bm\gamma\cdot\bm k
  \right)\xi^a
  -
  \frac a2 M_{ab}\bar\xi^a\xi^b,
  \qquad
  M_{ab}\equiv e_a{}^Ie_b{}^JM^{(\chi)}_{IJ},
  \label{eq:rescaled-chiralino-lagrangian}
\end{equation}
where $\xi^a=\xi_L^a+\xi_R^a$ and repeated frame indices are summed. The F-terms and velocities have frame components $f_a\equiv\MP^2e_a{}^Im_I$ and $v_a\equiv(e^{-1})^a{}_I\dot\Phi^I$, with
\begin{equation}
  |F|^2=\sum_af_a^2,
  \qquad
  |\dot\Phi|^2=\sum_av_a^2,
  \qquad
  \dot m=\frac{1}{\MP^2}\sum_af_av_a.
  \label{eq:sh-frame-data}
\end{equation}

\paragraph{Two chiral multiplets.}
All models in this work have $N=2$. Unitary gauge then leaves a single uneaten fermion, fixed up to normalization and a time-dependent chiral phase. It also removes the coupling of the gravitino to the goldstino, and the remaining gravitino--matter coupling is proportional to the scalar velocity, \Cref{eq:sh-longitudinal-mixing}. The longitudinal gravitino therefore couples only to the matter fermion along $\dot\Phi^I$, and a natural choice for the uneaten fermion is the canonically normalized velocity contraction $\hat\Upsilon\propto K_{I\bar J}\dot{\bar\Phi}^{\bar J}\chi^I$ in unitary gauge (App.~\ref{app:reduction}). With $U_A=(u_A^\ell,u_A^\Upsilon)^T$ and $U_B=(u_B^\ell,u_B^\Upsilon)^T$, the mode functions obey
\begin{equation}
  \ii\frac{\dd}{\dd\eta}
  \begin{pmatrix}
    U_A\\
    U_B
  \end{pmatrix}
  =
  \begin{pmatrix}
    a\,\mathsf M_2
    &-k(A_1\1_2+\ii\mathsf N)\\
    -k(A_1\1_2-\ii\mathsf N)
    &-a\,\mathsf M_2
  \end{pmatrix}
  \begin{pmatrix}
    U_A\\
    U_B
  \end{pmatrix},
  \qquad
  \mathsf N=
  \begin{pmatrix}
    A_2&\Delta\\
    \Delta&-A_2
  \end{pmatrix},
  \label{eq:half-modes-N2}
\end{equation}
where $\mathsf M_2=\diag(m_\ell,m_\Upsilon)$,
\begin{equation}
  m_\Upsilon
  =
  m_\ell-m+\sum_aM_{aa}
  =
  \left(-\frac12+\frac32A_1\right)m
  +\frac32HA_2
  +\sum_aM_{aa},
  \label{eq:half-real}
\end{equation}
and $\Delta=2(f_1v_2-f_2v_1)/\rho_{\rm SB}$. Its square is \Cref{eq:sh-wedge}, and we keep its sign rather than taking $|\Delta|$; the sign gives the orientation of the velocity relative to the F-term. \Cref{eq:half-modes-N2} is \Cref{eq:half-modes} in the basis $(\Psi^\ell,\hat\Upsilon)$, with $\mathsf B=\mathsf M_2$ and $\mathsf A=-(A_1\1_2-\ii\mathsf N)$. The mass matrix is diagonal in this basis, so the two fermions mix only through the gradient entries $\mp\ii k\Delta$, and the first and third rows reduce to \Cref{eq:sh-longitudinal-modes} when $\Delta=0$. Since $\mathsf N^2=(A_2^2+\Delta^2)\1_2$, we have $\mathsf A^\dagger\mathsf A=(A_1\1_2+\ii\mathsf N)(A_1\1_2-\ii\mathsf N)=(c_s^2+\Delta^2)\1_2=\1_2$, as unitarity requires.\footnote{For a minimal K\"ahler metric this is the system of Ref.~\cite{Nilles:2001fg}, Eqs.~(4.34)--(4.36). For a general metric it follows from the covariant equations of Ref.~\cite{Kallosh:2000ve}, with the covariant mass matrix \Cref{eq:chiral-mass} in the trace (App.~\ref{subsec:helicity-half-app}).} The part of the velocity contraction orthogonal to the goldstino vanishes where $\Delta=0$, so the normalization of $\hat\Upsilon$ contains $1/\Delta$. Because $\Delta$ keeps its sign, every coefficient of \Cref{eq:half-modes-N2} is smooth through these points, and so is $\hat\Upsilon$. In Model~I, for example, $\Delta\propto\dot\phi$ changes sign at every turning point of the inflaton. For $N>2$ the direction of $\hat\Upsilon$ within the uneaten space is undefined at $\Delta=0$, and we need a construction that is regular for any $N$.

\paragraph{General number of chiral multiplets.}

To construct the goldstino and the uneaten fermions for any $N$, we write the frame components in polar form,
\begin{equation}
  f_a=r_a\cos\theta_a,
  \qquad
  v_a=r_a\sin\theta_a,
  \qquad
  r_a^2=f_a^2+v_a^2,
  \qquad
  \sum_ar_a^2=\rho_{\rm SB}.
  \label{eq:sh-breaking-angles}
\end{equation}
Pure F-term breaking in direction $a$ corresponds to $\theta_a=0$ and pure kinetic breaking to $\theta_a=\pi/2$, modulo $\pi$. Where $(f_a,v_a)$ passes through zero we let $r_a$ change sign, as for $\Delta$, so that $\theta_a$ stays continuous. With $\alpha_a=r_a/\sqrt{\rho_{\rm SB}}$, the normalized goldstino is $\sum_a\alpha_ae^{-\ii\gamma^0\theta_a}\xi^a$ (App.~\ref{app:reduction}), and unitary gauge sets it to zero. The chiral fermions are then $\xi^a=e^{\ii\gamma^0\theta_a}E_{an}\tilde\xi^n$, where the columns of the $N\times(N-1)$ matrix $E$ complete $\alpha$ to an orthonormal basis,
\begin{equation}
  O=(\alpha,E),
  \qquad
  O^TO=\1_N,
  \qquad
  \dot E=-\alpha\dot\alpha^TE.
  \label{eq:sh-uneaten-transport}
\end{equation}
This transport law preserves $E^TE=\1_{N-1}$ and $E^T\alpha=0$, and fixes the remaining $O(N-1)$ freedom by $E^T\dot E=0$. The matrices of \Cref{eq:half-modes} are then
\begin{equation}
  \mathsf A=O^Te^{2\ii\Theta}O,
  \qquad
  \mathsf B=
  \begin{pmatrix}
    m_\ell&0\\
    0&\tilde{\mathsf M}
  \end{pmatrix},
  \qquad
  \tilde{\mathsf M}
  =
  E^T\left[
    e^{-\ii\Theta}Me^{\ii\Theta}+\dot\Theta
  \right]E,
  \label{eq:half-AB}
\end{equation}
with $\Theta=\diag(\theta_1,\ldots,\theta_N)$. The rates $\dot\theta_a$ follow from the background equations (App.~\ref{app:reduction}). The uneaten fermions can also mix with each other through the $(N-1)\times(N-1)$ block $\tilde{\mathsf M}$. In this frame the sound speed is
\begin{equation}
  c_s=|\mathsf A_{11}|=\left|\sum_a\alpha_a^2e^{2\ii\theta_a}\right|.
  \label{eq:sh-cs-angles}
\end{equation}
Each direction contributes its weight $\alpha_a^2$ with phase $2\theta_a$, which is close to $0$ if the direction is dominated by its F-term and close to $\pi$ if it is dominated by its velocity. When two such directions have comparable weights, their contributions nearly cancel and $c_s$ is small. For $N=2$, the bases $(\Psi^\ell,\tilde\xi^1)$ and $(\Psi^\ell,\hat\Upsilon)$ differ by a time-dependent chiral rotation of the uneaten fermion, whose derivative shifts its mass from $\tilde{\mathsf M}$ to $m_\Upsilon$.

\paragraph{Mixing and particle production.}
For the longitudinal mode taken alone, \Cref{eq:sh-longitudinal-modes} gives $\omega_k=(c_s^2k^2+a^2m_\ell^2)^{1/2}$. Where $c_s\to0$ the gap no longer grows with $k$, while the gradient entry $c_sk$ changes at a rate proportional to $k$, so modes of arbitrarily high momentum become nonadiabatic and the production grows without bound in the ultraviolet~\cite{Kolb:2021xfn}. In the coupled system the diagonal entry $c_sk$ is only part of the gradient term, and the gradient couplings to matter supply the rest, $k^2c_s^2+k^2\Delta^2=k^2$. At high momentum the energies are $\pm k$ for any $c_s$, and the positive-energy eigenvectors are the columns of $(\1_N,\mathsf A)^T/\sqrt2$. Because $\mathsf A$ is unitary and smooth, these eigenvectors change only at the rate of the background, even where $c_s=0$. Modes with $k/a$ above the masses and the rates of background variation therefore remain adiabatic, and the catastrophic production is absent (\Cref{subsec:cgpp-fermions}), as found in specific models in Refs.~\cite{Dudas:2021njv,Antoniadis:2021jtg}. A nilpotent stabilizer field, which removes only the sgoldstino, leaves this structure intact. If an orthogonal constraint removes the uneaten fermion, as in Ref.~\cite{Kolb:2021xfn}, the longitudinal mode is left alone, and the catastrophic production returns wherever $c_s$ vanishes. High-momentum production can still arise from other sources, such as decays of oscillating fields, which we find in the examples below.

\paragraph{Reheating.}
The relations above assume that the chiral multiplets are the only source of the background, so that $\rho_{\rm SB}=3\MP^2(H^2+\mgrav^2)$. During reheating the inflaton decays into radiation, which contributes to $H$ but not to $\rho_{\rm SB}$. The coefficients of the gravitino block are set by the geometry, $A_1=(p-3\MP^2m^2)/(\rho+3\MP^2m^2)$ and $A_2=2\MP^2\dot m/(\rho+3\MP^2m^2)$ with the total $\rho$ and $p$, while the mixing is set by the velocities of the chiral fields. The sum rule \Cref{eq:sh-mixing-sum-rule} then holds only up to terms of order $\rho_r/\rho$. In Model~I these terms are small where it matters: the zeros of $c_s$ occur at $a/a_{\rm e}\simeq1.3$--$1.6$, when $\rho_r/\rho\lesssim1\%$ and the inflaton velocity keeps $\Delta$ large. After the inflaton has decayed, $v_a=0$ and the mixing vanishes. For constant $\mgrav$ and $p=w\rho$, $c_s=|\mgrav^2-wH^2|/(\mgrav^2+H^2)$ then vanishes at $H=\mgrav/\sqrt w$, which is $\sqrt3\,\mgrav$ during radiation domination. In Model~I, $H\ll\mgrav$ by the end of reheating, so this zero does not occur. Where it does, it is an artifact of a fluid that is not part of the supergravity background. The plasma also breaks supersymmetry, and Ref.~\cite{Leigh:1995jw} argued that this does not enhance gravitino production; we expect its fermions to supply the missing mixing.

\section{Cosmological gravitational particle production}
\label{sec:cgpp}
We compute the production with the Bogoliubov method~\cite{Parker:1968mv,Parker:1969au,Parker:1971pt,Birrell:1982ix,Parker:2009uva,Ford:2021clc,Kolb:2023ydq}. The fluctuations are free fields on the classical background $\{a(\eta),\Phi^I(\eta)\}$, and for each comoving momentum $k$ we proceed in three steps. We start the mode deep inside the horizon during inflation, where $k/a$ is much larger than $H$ and all masses, in the positive-frequency adiabatic vacuum, which there reduces to the Bunch--Davies vacuum~\cite{Bunch:1978yq}. We then integrate the background equations \Cref{eq:background-eom} and, along their solution, the mode equations: \Cref{eq:sc-modes} for the imaginary scalars, \Cref{eq:sh-transverse-modes} for the transverse gravitino, and \Cref{eq:half-modes-N2} for the helicity-$\frac12$ system, through the end of inflation and the inflaton oscillations. Because the same equations hold in both regimes, one evolution gives the production during and after inflation, including the part that a Boltzmann treatment attributes to scattering of the inflaton condensate~\cite{Kaneta:2022gug,Chakraborty:2025zgx}. Finally, at a late time we expand the evolved mode in the instantaneous positive- and negative-frequency solutions, \Cref{eq:scalar-projection,eq:fm-bogoliubov}. This readout is reliable once the mode evolves adiabatically again, which we check by varying the readout time (\Cref{sec:scalars,subsec:cgpp-fermions}). The coefficient $\beta_k$ of the negative-frequency part gives the occupation $n_k=|\beta_k|^2$, summed over the initial modes when the fields mix. For bosons the Bogoliubov coefficients satisfy $\alpha_k^\dagger\alpha_k-\beta_k^\dagger\beta_k=\1$, so $n_k$ is unbounded, while for fermions $\alpha_k^\dagger\alpha_k+\beta_k^\dagger\beta_k=\1$, so $n_k\leq1$.

With $p=k$ the comoving momentum, the spectrum of the comoving number density and the comoving number density are
\begin{equation}
  a^3n_p=g\,\frac{p^3}{2\pi^2}\,n_k\Big|_{k=p},
  \qquad
  a^3n=\int_0^\infty\frac{\dd p}{p}\,a^3n_p,
  \label{eq:cgpp-number}
\end{equation}
where $g$ counts the spin states, $g=1$ for a real scalar and $g=2$ for the two helicities of a fermion. If the logarithmic integral for $a^3n_p$ is finite, then $a^3n \simeq \max[n_p]$.

Once production ends, $a^3n$ is conserved in the absence of number-changing interactions or decays. For a stable species of mass $m_X$ that is nonrelativistic today, a matter-dominated reheating era followed by entropy conservation gives~\cite{Kolb:2023ydq}
\begin{equation}
  \frac{\Omega_Xh^2}{0.12}
  \simeq
  \left(\frac{m_X}{\He}\right)
  \left(\frac{\He}{10^{12}\,{\rm GeV}}\right)^2
  \left(\frac{\TRH}{10^9\,{\rm GeV}}\right)
  \left(
    \frac{1}{10^{-5}}\frac{a^3n_X}{a_{\rm e}^3\He^3}
  \right),
  \label{eq:cgpp-relic}
\end{equation}
where $a_{\rm e}$ and $\He$ are the scale factor and the Hubble rate at the end of inflation and $\TRH$ is the reheating temperature. We therefore quote spectra in units of $a_{\rm e}^3\He^3$. Section~\ref{sec:scalars} gives the initial conditions and the projection for the scalars, and \Cref{subsec:cgpp-fermions} for the fermions.

\subsection{Scalar production}
\label{sec:scalars}
We expand $\Phi^I=(\phi^I+\ii\phi^{N+I})/\sqrt2$, which defines the real fields $\phi^i$, $i=1,\ldots,2N$, and their metric $G_{ij}$ by $G_{ij}\dd\phi^i\dd\phi^j=2K_{I\bar J}\dd\Phi^I\dd\bar\Phi^{\bar J}$, so that the kinetic term is $\frac12G_{ij}\partial_\mu\phi^i\partial^\mu\phi^j$. On the real trajectories of \Cref{subsec:superhiggs-reduction}, $G_{ij}$ is block diagonal, with both $N\times N$ blocks equal to $K_{I\bar J}$. This holds only on the real slice: derivatives of $G_{ij}$ in the imaginary directions, which enter its connection and curvature, need not vanish. In spatially flat gauge, after the scalar metric perturbations are eliminated with the Einstein constraints, the covariant field fluctuations $Q^i$, which equal $\delta\phi^i$ at linear order in this gauge, obey~\cite{Sasaki:1995aw,Gordon:2000hv,Gong:2011uw,Kaiser:2012ak}
\begin{equation}
  D_t^2Q^i+3HD_tQ^i
  +\left(\frac{k^2}{a^2}\delta^i{}_j+\cM^i{}_j\right)Q^j=0,
  \label{eq:Q-equation}
\end{equation}
where $D_tQ^i=\dot Q^i+\Gamma^i{}_{jk}\dot\phi^jQ^k$ with $\Gamma^i{}_{jk}$ the Christoffel symbols of $G_{ij}$, and
\begin{equation}
  \cM^i{}_j
  =
  G^{ik}V_{;kj}
  -R^i{}_{\ell mj}\dot\phi^\ell\dot\phi^m
  -\frac{1}{a^3\MP^2}
  D_t\left(\frac{a^3}{H}\dot\phi^i\dot\phi_j\right),
  \label{eq:scalar-mass}
\end{equation}
with $V_{;ij}=\partial_i\partial_jV-\Gamma^k{}_{ij}\partial_kV$, $\dot\phi_j=G_{jk}\dot\phi^k$ and $[\nabla_k,\nabla_l]X^i=R^i{}_{jkl}X^j$. The three terms are the covariant Hessian, the field-space curvature, and the metric perturbations. We evaluate $\cM$ directly from $K$ and $V$, and its supergravity form is given in App.~\ref{app:scalars}.

In a parallel-transported orthonormal frame, which gives the fluctuations canonical kinetic terms,
\begin{equation}
  G_{ij}e_a{}^ie_b{}^j=\delta_{ab},
  \qquad
  D_te_a{}^i=0,
  \qquad
  Q^i=\frac{e_a{}^i}{a}\varphi^a,
  \label{eq:parallel-frame}
\end{equation}
the mode functions of the canonical fields $\varphi^a$ form a matrix $\chi_k$ that satisfies
\begin{equation}
  \chi_k''+\omega_k^2\chi_k=0,
  \qquad
  \omega_k^2
  =
  k^2\1+a^2\cM_{\rm f}-\frac{a''}{a}\1,
  \qquad
  (\cM_{\rm f})_{ab}=e_a{}^ie_b{}^j\cM_{ij},
  \label{eq:sc-modes}
\end{equation}
where $\cM_{ij}=G_{ik}\cM^k{}_j$, with $\cM^k{}_j$ from \Cref{eq:scalar-mass}. Each column of $\chi_k$ is the mode that starts in the vacuum of one initial eigenmode, labeled by $A$ in \Cref{eq:scalar-initial-data}, and the columns are normalized by
\begin{equation}
  \chi_k^\dagger\chi_k'-\chi_k'^\dagger\chi_k=-\ii\1,
  \qquad
  \chi_k^T\chi_k'-\chi_k'^T\chi_k=0,
  \label{eq:sc-wronskian}
\end{equation}
which the evolution preserves because $\omega_k^2$ is real and symmetric. Parallel transport removes the connection from the time derivative but does not diagonalize the mass matrix.

On the real trajectories of \Cref{subsec:superhiggs-reduction}, the real and imaginary fluctuations, $Q^I$ and $Q^{N+I}$, decouple into two $N\times N$ systems. The real block contains the curvature perturbation, which mixes with the isocurvature fluctuations through the turning of the trajectory and the metric perturbation term, and this complicates its particle interpretation. The imaginary components have no background value, so the metric perturbation term of \Cref{eq:scalar-mass} vanishes in their block. They are spectators with well-defined occupations, and in all examples we evolve this block with all its couplings, so that $\chi_k$ is an $N\times N$ matrix. Supergravity generically gives scalars masses of order $H$ during inflation~\cite{Copeland:1994vg,Dine:1995kz}, and in our benchmarks the imaginary block has no light eigenmode during the last $e$-folds, so its occupations approach constants at long wavelengths.

At an early adiabatic time, let the orthogonal matrix $\mathcal O_{\rm in}$ diagonalize the frequency matrix, $\mathcal O_{\rm in}^T\omega_k^2\mathcal O_{\rm in}=\diag(\omega_{k,B,\rm in}^2)$ with $\omega_{k,B,\rm in}>0$. At leading adiabatic order, the initial conditions are
\begin{equation}
    (\chi_k)_{aB}=\frac{(\mathcal O_{\rm in})_{aB}}{\sqrt{2\omega_{k,B,\rm in}}},
  \qquad
  (\chi_k')_{aB}=-\ii\,\omega_{k,B,\rm in}(\chi_k)_{aB},
  \label{eq:scalar-initial-data}
\end{equation}
with no sum over $B$. They satisfy \Cref{eq:sc-wronskian} and reduce to the Bunch--Davies conditions~\cite{Bunch:1978yq} when $\omega_k^2\simeq k^2\1$. During the inflaton oscillations $a''/a\simeq a^2H^2/2$, so $\omega_k^2$ can be negative at small $k$ for a scalar lighter than $H/\sqrt2$. We evolve through such intervals and read out only once $\omega_k^2$ is positive and the evolution is adiabatic. In this late regime the out solutions are built in the same way as the initial conditions, with $\mathcal O_{\rm out}$ diagonalizing $\omega_k^2$ at the readout time, $(\chi_k^{\rm out})_{aA}\simeq(\mathcal O_{\rm out})_{aA}\,e^{-\ii\Phi_{k,A}}/\sqrt{2\omega_{k,A}}$ with $\Phi_{k,A}=\int^\eta\omega_{k,A}\,\dd\eta'$. The evolved modes are expanded as $\chi_k^{\rm in}=\chi_k^{\rm out}\alpha_k+\chi_k^{\rm out*}\beta_k$, with
\begin{equation}
  \alpha_k
  =
  \ii\left(
    \chi_k^{{\rm out}\dagger}\chi_k^{{\rm in}\prime}
    -\chi_k^{{\rm out}\prime\dagger}\chi_k^{\rm in}
  \right),
  \qquad
  \beta_k
  =
  -\ii\left(
    \chi_k^{{\rm out}T}\chi_k^{{\rm in}\prime}
    -\chi_k^{{\rm out}\prime T}\chi_k^{\rm in}
  \right),
  \label{eq:scalar-projection}
\end{equation}
and $\alpha_k^\dagger\alpha_k-\beta_k^\dagger\beta_k=\1$. Production is efficient where an eigenfrequency changes quickly, $|\omega_{k,A}'|\gtrsim\omega_{k,A}^2$, or where the eigenvectors of $\omega_k^2$ rotate quickly compared with the frequencies. The element $\beta_{k,AB}$ is the negative-frequency amplitude of out species $A$ in the mode that starts in initial eigenmode $B$, and the occupation of out species $A$ is
\begin{equation}
  n_{k,A}=(\beta_k\beta_k^\dagger)_{AA}=\sum_B|\beta_{k,AB}|^2,
  \label{eq:scalar-number-spectrum}
\end{equation}
and its spectrum follows from \Cref{eq:cgpp-number}.

\subsection{Fermion production}
\label{subsec:cgpp-fermions}
\paragraph{Transverse gravitino.}
Each helicity of the transverse gravitino obeys \Cref{eq:sh-transverse-modes}, with $|u_{A,k}^t|^2+|u_{B,k}^t|^2=1$~\cite{Peloso:2000hy,Chung:2011ck,Kolb:2023ydq}. The instantaneous energies are $\pm\omega_k$, with $\omega_k=\sqrt{k^2+a^2m^2}$. We expand in the corresponding eigenvectors,
\begin{equation}
  \begin{pmatrix}
    u_{A,k}^t\\u_{B,k}^t
  \end{pmatrix}
  =
  \tilde\alpha_k e^{-\ii\Phi_k}
  \begin{pmatrix}
    \sqrt{\dfrac{\omega_k+am}{2\omega_k}}\\[8pt]
    \sqrt{\dfrac{\omega_k-am}{2\omega_k}}
  \end{pmatrix}
  +
  \tilde\beta_k e^{\ii\Phi_k}
  \begin{pmatrix}
    -\sqrt{\dfrac{\omega_k-am}{2\omega_k}}\\[8pt]
    \sqrt{\dfrac{\omega_k+am}{2\omega_k}}
  \end{pmatrix},
  \qquad
  \Phi_k=\int^\eta\omega_k\,\dd\eta',
  \label{eq:cgpp-fermion-ansatz}
\end{equation}
where the tilde marks coefficients defined at every time, as opposed to the Bogoliubov coefficient $\beta_k$, which compares the in mode with the out solutions once the evolution is adiabatic again. They obey
\begin{equation}
  \tilde\alpha_k'
  =
  -\frac{k(am)'}{2\omega_k^2}\,
  e^{2\ii\Phi_k}\tilde\beta_k,
  \qquad
  \tilde\beta_k'
  =
  \frac{k(am)'}{2\omega_k^2}\,
  e^{-2\ii\Phi_k}\tilde\alpha_k,
  \qquad
  (am)'=a^2(Hm+\dot m),
  \label{eq:cgpp-fermion-ab}
\end{equation}
with $|\tilde\alpha_k|^2+|\tilde\beta_k|^2=1$. Starting from $\tilde\alpha_k=1$ and $\tilde\beta_k=0$, $\tilde\beta_k$ is sourced wherever $(am)'\neq0$, so the transverse gravitino is produced both by the expansion and by the change of its mass. Projecting onto the negative-energy eigenvector gives
\begin{equation}
  |\tilde\beta_k|^2
  =
  \frac12
  -
  \frac{am}{2\omega_k}
  \left(|u_{A,k}^t|^2-|u_{B,k}^t|^2\right)
  -
  \frac{k}{\omega_k}\Ree\left(u_{A,k}^{t*}u_{B,k}^t\right),
  \label{eq:cgpp-fermion-occupation}
\end{equation}
and the occupation per helicity is its late-time value, $n_k^t=|\beta_k|^2=|\tilde\beta_k(\eta\to\infty)|^2$, which obeys the Pauli limit $0\leq n_k^t\leq1$. For $k>0$ the eigenvectors depend smoothly on $am$, so a zero of $m$ is a regular point of the evolution.
\paragraph{Longitudinal gravitino.}
Taken alone, the longitudinal gravitino is the helicity-$\frac12$ part of a Rarita--Schwinger field of mass $m(\eta)$. With the Friedmann equations, its coefficients \Cref{eq:sh-longitudinal-coefficients} take the form
\begin{equation}
  A_1
  =
  \frac{p-3\MP^2m^2}{\rho+3\MP^2m^2},
  \qquad
  A_2
  =
  \frac{2\MP^2\dot m}{\rho+3\MP^2m^2},
  \label{eq:fm-A-fluid}
\end{equation}
where $\rho$ and $p$ are the background energy density and pressure. In this form $c_s=(A_1^2+A_2^2)^{1/2}$ is the sound speed of an isolated Rarita--Schwinger field~\cite{Hasegawa:2017hgd,Kolb:2021xfn,Kolb:2025raritron}. In supergravity the mixing with the matter fermions completes the gradient term (\Cref{subsec:physical-fermions}), so the production of the longitudinal gravitino follows from the coupled system.
\paragraph{Coupled helicity-\texorpdfstring{$\frac12$}{1/2} system.}
For each helicity, the $N$ positive-frequency in modes of \Cref{eq:half-modes} form the columns of a $2N\times N$ matrix $\mathcal U_k$, normalized by $\mathcal U_k^\dagger\mathcal U_k=\1_N$. At leading adiabatic order, its initial columns are the normalized positive-energy eigenvectors of the Hamiltonian. When $k/a$ is large compared with the mass scales and background variation rates, they approach the columns of $(\1_N,\mathsf A)^T/\sqrt2$. In the out regime, let $\mathcal W_k$ and $\mathcal V_k$ contain the positive- and negative-frequency solutions, together forming a complete orthonormal basis~\cite{Nilles:2001fg}, with columns labeled by the out species. Then
\begin{equation}
  \mathcal U_k
  =
  \mathcal W_k\alpha_k+\mathcal V_k\beta_k,
  \qquad
  \alpha_k=\mathcal W_k^\dagger\mathcal U_k,
  \qquad
  \beta_k=\mathcal V_k^\dagger\mathcal U_k,
  \label{eq:fm-bogoliubov}
\end{equation}
with $\alpha_k^\dagger\alpha_k+\beta_k^\dagger\beta_k=\1_N$, and the occupation of species $j$ is
\begin{equation}
  n_{k,j}
  =
  (\beta_k\beta_k^\dagger)_{jj}
  =
  \sum_B|\beta_{k,jB}|^2,
  \qquad
  0\leq n_{k,j}\leq1.
  \label{eq:fm-occupation}
\end{equation}
Its spectrum follows from \Cref{eq:cgpp-number}. For a single two-component mode, such as the transverse gravitino, \Cref{eq:fm-occupation} reduces to \Cref{eq:cgpp-fermion-occupation}. Evaluating \Cref{eq:fm-bogoliubov} with the instantaneous eigenvectors at an intermediate time gives time-dependent occupations, the analog of $|\tilde\beta_k|^2$, which become the occupations of \Cref{eq:fm-occupation} once the evolution is adiabatic.
\paragraph{Final species.}
We define the species in the stationary supersymmetry-breaking vacuum, where $v_a=0$, $\mathsf A=\1_N$ and $m_\ell=-m$. There the longitudinal gravitino decouples from the $N-1$ matter fermions and has mass $\mgrav$, and the matter mass matrix is $M_{ab}$ restricted to the directions orthogonal to $f_a$. Because the goldstino direction changes during the evolution, intermediate flavor occupations need not equal the final gravitino abundance~\cite{Nilles:2001ry,Nilles:2001fg}. On real trajectories the two helicities of each sector have equal occupations, and the comoving gravitino number is
\begin{equation}
  a^3n_{3/2}
  =
  \int_0^\infty\frac{\dd p}{p}
  \left(a^3n_p^t+a^3n_p^\ell\right),
  \label{eq:fm-number}
\end{equation}
where $a^3n_p^t$ and $a^3n_p^\ell$ are the transverse and longitudinal spectra of \Cref{eq:cgpp-number}, with $g=2$ for the two helicities.

We read out the spectra while the inflaton still oscillates and label each branch by its limit in this vacuum. The out references are the positive- and negative-energy eigenvectors of the instantaneous Hamiltonian, corrected at first order in the adiabatic expansion. At zeroth order, a mode still driven by the oscillating background carries a spurious occupation, which this correction removes at leading order. Deep inside the horizon the correction is negligible, so the in modes start from the zeroth-order eigenvectors. We check that the spectra are stable under changes of the readout time and of the numerical accuracy, identify unconverged results explicitly, and do not interpret spectra evaluated while production continues as final abundances.
\paragraph{Adiabaticity.}
Particle production results from nonadiabatic mode evolution. For a fermion, the evolution is nonadiabatic when the instantaneous eigenvectors rotate quickly compared with the energy. A change of the energies alone does not produce particles. We write the Hamiltonian of a two-component mode, such as \Cref{eq:sh-transverse-modes,eq:sh-longitudinal-modes}, as $\bm h\cdot\bm\sigma$, with $\bm\sigma$ the Pauli matrices. The energies are then $\pm\omega_k$ with $\omega_k=|\bm h|$, the eigenvectors follow the direction $\hat{\bm h}=\bm h/\omega_k$, and the nonadiabaticity is measured by
\begin{equation}
  \mathcal A_k\equiv\frac{|\hat{\bm h}'|}{\omega_k}.
  \label{eq:adiabaticity-def}
\end{equation}
Production is efficient where $\mathcal A_k\gtrsim1$. For the transverse gravitino, $\bm h=(k,0,am)$ and $\mathcal A_k=k|(am)'|/\omega_k^3$, the fermion measure of Ref.~\cite{Kolb:2023ydq}. It differs from the scalar measure $|\omega_k'|/\omega_k^2$, which Ref.~\cite{Kolb:2021xfn} used as a heuristic.

For the longitudinal mode taken alone, $\bm h=(-kA_1,kA_2,am_\ell)$ and $\omega_k^2=c_s^2k^2+a^2m_\ell^2$, so that
\begin{equation}
  \mathcal A_k
  =
  \frac{k}{\omega_k^3}
  \Big[
    \big(am_\ell A_1'-(am_\ell)'A_1\big)^2
    +\big(am_\ell A_2'-(am_\ell)'A_2\big)^2
    +k^2\big(A_1A_2'-A_2A_1'\big)^2
  \Big]^{1/2}.
  \label{eq:adiabaticity-iso}
\end{equation}
In the vacuum, $A_1=-1$ and $A_2=0$, and \Cref{eq:adiabaticity-iso} reduces to $k|(am)'|/\omega_k^3$. Where $c_s=0$, $A_1=A_2=0$, $m_\ell=m/2$ and $\omega_k=a|m_\ell|$, so that
\begin{equation}
  \mathcal A_k\big|_{c_s=0}
  =
  \frac{k\,\big|(A_1+\ii A_2)'\big|}{(am_\ell)^2},
  \label{eq:adiabaticity-zero}
\end{equation}
which grows linearly with $k$. Near the zero, at $\eta=\eta_0$, the gradient entry $-k(A_1+\ii A_2)$ passes linearly through zero, and a mode that starts on the positive-energy branch ends on the negative-energy branch with probability
\begin{equation}
  |\beta_k|^2=\exp\left[-\frac{\pi(am_\ell)^2}{k\,|(A_1+\ii A_2)'|}\right].
  \label{eq:sweep}
\end{equation}
In complex time this is the Stokes phenomenon of the turning points $\eta_c=\eta_0\pm\ii\,am_\ell/(k|(A_1+\ii A_2)'|)$, at which $\omega_k=0$~\cite{Hashiba:2022bzi}. These turning points approach the real axis as $k$ grows, so $|\beta_k|^2\to1$ and modes of arbitrarily high momentum are produced, which is the catastrophic production of Ref.~\cite{Kolb:2021xfn}.

In the coupled system the same criterion applies to the $2N$-component eigenvectors. At high momentum the energies are $\pm k$ and the positive-energy eigenvectors are the columns of $(\1_N,\mathsf A)^T/\sqrt2$ (\Cref{subsec:physical-fermions}). They rotate into the negative-energy eigenvectors at the rate $\frac12\|\mathsf A^\dagger\mathsf A'\|$, which is set by the background through $\theta_a$ and $\alpha_a$, so the nonadiabaticity is of order $\|\mathsf A'\|/k$ and falls with $k$ for any $c_s$. A zero of $c_s$ is a zero of the single entry $\mathsf A_{11}$, while the unitary matrix $\mathsf A$ stays smooth. The isolated longitudinal mode keeps only this entry, whose phase jumps by $\pi$ at the zero. Modes with $k/a$ above the masses and the background rates therefore stay adiabatic where $c_s=0$, as stated in \Cref{subsec:physical-fermions}. High-momentum production in the coupled system is instead perturbative. It occurs where the oscillating background resonates with the phase of a pair of modes, which corresponds to the decays and annihilations of the oscillating fields found in the examples. In Model~I, for example, $m_\Upsilon=m_\ell$ and the energies $\pm(k^2+a^2m_\ell^2)^{1/2}$ do not depend on $\Delta$, yet the rotation of $\mathsf A$ produces the inflaton decay into $\psi_\ell\tilde\xi$.

\section{Supergravity Models}
\label{sec:examples}

Many models of inflation have been built in supergravity~\cite{Kawasaki:2000yn,Kallosh:2010xz,Kallosh:2010ug,Ferrara:2010yw,Ferrara:2010in,Kallosh:2011qk,Kallosh:2013oma,Kallosh:2013pby,Kallosh:2013lkr,Kallosh:2013yoa,Ferrara:2013rsa,Ellis:2013xoa,Kallosh:2014xwa,Kallosh:2014via,Kallosh:2014hxa,Kallosh:2014rga,Kallosh:2014vja,Ferrara:2014kva,Carrasco:2015pla,Carrasco:2015uma,Carrasco:2015iij,Kallosh:2015lwa,McDonough:2016der,Dudas:2016eej,Kallosh:2017wnt,Kallosh:2021fvz,Kallosh:2022feu,Kallosh:2025jsb,Kallosh:2026qrc}
but building one is not straightforward. Consider for instance an ${\cal N}=1$ supergravity model of a single chiral superfield $\Phi$ with $K=\Phi\bar\Phi$ and $W=\frac12\mu\Phi^2$. Near $\Phi=0$ the potential is $V\simeq\frac12\mu^2\phi^2$, with $\phi=\sqrt2|\Phi|$, which looks like a viable model of quadratic inflation. However a closer inspection reveals severe problems: the factor $e^{K/\MP^2}$ generates an infinite tower of terms suppressed by $\phi/\MP$, which spoil the flatness of the potential at large field values; the phase of $\Phi$ is massless during and after inflation, potentially generating unsuppressed isocurvature perturbations; at the minimum, $\Phi=0$, $W=0$, so supersymmetry is restored when inflation ends and the gravitino is massless; and finally, there is no control over the potential in the minimum: it is fixed to supersymmetric Minkowski space. 

This simple model illustrates the challenges faced by any model of inflation in supergravity, a list which includes:
\begin{itemize}
\item The $\eta$-problem: the flatness of the inflaton potential ($V'$ and $V''$) should be protected against the corrections of order $H^2$ generated by $e^{K/\MP^2}$~\cite{Copeland:1994vg,Dine:1995kz}.
\item Stabilization: all scalars should be stabilized, namely have a positive mass squared, both during and after inflation. 
\item Supersymmetry breaking: the model should admit a vacuum with broken supersymmetry.
\item Vacuum energy: the minimum of the potential should be tuneable to Minkowski or a small positive cosmological constant.
\end{itemize}
These challenges are interrelated; for example, the fields and terms added to stabilize the potential also change how supersymmetry is broken.

These challenges can be addressed by utilizing symmetries and by introducing new fields. For example, a K\"ahler potential with a flat direction, $K=-\frac{1}{2}(\Phi-\bar\Phi)^2$~\cite{Kawasaki:2000yn}, which is flat along the direction ${\rm Re}\,\Phi\equiv\phi/\sqrt{2}$, removes the $\eta$-problem along $\phi$ and generates a mass for ${\rm Im}\,\Phi\equiv\chi/\sqrt{2}$, at the cost of destabilizing the potential at large field values: with the same superpotential, $V(\phi)=\frac{1}{16}\mu^2\phi^2(8-3\phi^2/\MP^2)$. The potential can in turn be stabilized by adding a second field $S$, with superpotential $W=\mu\Phi S$ and a canonical Kähler potential for $S$~\cite{Kawasaki:2000yn}. The potential, for ${\rm Im}\,\Phi=0$ and $S=0$, is now exactly $V=\frac{1}{2}\mu^2\phi^2$; however, the fields ${\rm Re}\,S$ and ${\rm Im}\,S$ have mass $\mu$, identical to the inflaton, and hence cannot be neglected during inflation; the inflationary dynamics are generically multifield. Bringing the model to single-field quadratic inflation requires an additional stabilizing term in the K\"{a}hler potential, $\delta K=-(S\bar S)^2/\Lambda^2$, which raises the mass squared of both components of $S$ by $\delta m_S^2=2\mu^2\phi^2/\Lambda^2$, large during inflation for small $\Lambda$~\cite{Kallosh:2010xz,Kallosh:2010ug,Dudas:2012wi}. The exit from inflation to a supersymmetry-breaking vacuum still requires a further modification of the superpotential. In the limit $\Lambda \rightarrow 0$ the bosonic sector of these models becomes equivalent to that of nilpotent superfield models~\cite{Rocek:1978nb,Komargodski:2009rz,Antoniadis:2014oya,Ferrara:2014kva,Kallosh:2014via} wherein $S$ descends from a superfield ${\bf S}$ which satisfies the superspace constraint equation ${\bf S}^2(x,\theta)=0$.

A simple way to categorize these modifications is by the relative contributions to supersymmetry breaking along the trajectory, namely, by the relative size of $D_{\Phi}W$ and $D_S W$: from supersymmetry breaking purely by the superfield that hosts the inflaton, to supersymmetry breaking purely in the stabilizer direction $S$. Incidentally, this choice directly impacts gravitational particle production through the sound speed of the longitudinal gravitino, \Cref{eq:sh-wedge,eq:sh-longitudinal-sound-speed},
\begin{equation}
  c_s^2=1-\frac{4|\dot\Phi|^2|F|^2}{\left(|\dot\Phi|^2+|F|^2\right)^2}\sin^2\theta,
  \qquad
  \cos\theta=\frac{|K_{I\bar J}\dot\Phi^I\bar F^{\bar J}|}{|\dot\Phi|\,|F|},
\end{equation}
where $\theta$ is the angle between the scalar velocity and the F-term in field space. The sound speed therefore depends on how inflation and supersymmetry breaking are arranged in field space: $c_s=1$ when the velocity and the F-term are parallel, and $c_s$ vanishes only if they are orthogonal and $|\dot\Phi|=|F|$.

Motivated by these model-building challenges and their connection to the gravitino sound speed, we consider three representative models. All three models have a shift-symmetric K\"ahler potential, flat along ${\rm Re}\,\Phi$, and a stabilizer field $S$, which together realize quadratic inflation free from the problems listed above. In Models~I and~II the inflaton potential comes from the K\"ahler coupling of $\Phi$ to $S$, with $W=M\MP S+W_0$~\cite{McDonough:2016der,Kallosh:2017wnt}, and in Model~III it comes from the superpotential~\cite{Dudas:2016eej,Dudas:2021njv}. The models differ in how strongly $S$ is stabilized and in whether the inflaton breaks supersymmetry:
\begin{itemize}[leftmargin=3cm]
    \item[{\bf Model I:}] inflation with a strongly stabilized supersymmetry-breaking field;
    \item[{\bf Model II:}] inflation with a weakly stabilized supersymmetry-breaking field;
    \item[{\bf Model III:}] inflation with supersymmetry breaking along the inflationary direction.
\end{itemize}
These choices lead to different evolutions of the background and of the supersymmetry breaking, and therefore of the sound speed of the longitudinal gravitino. For each model we study two or three parameter choices.

In Models I and II the inflaton has a shift symmetric kinetic term~\cite{Kawasaki:2000yn}, and its coupling to the supersymmetry-breaking field $S$ generates the potential. Following Ref.~\cite{Dudas:2021njv}, we replace the nilpotent stabilizer of Ref.~\cite{Kolb:2021xfn} by a quartic K\"ahler term~\cite{Dudas:2012wi},
\begin{align}
    K &=
    -\frac{1}{2}(\Phi-\bar\Phi)^2
    +\frac{S\bar S}{Y}
    -\frac{(S\bar S)^2}{\Lambda^2}, \quad Y = 1+\frac{\mu^2}{\MP^2M^2}|\Phi|^2,
     \label{eq:model_I_KW_P}
    \\ 
    W &= \MP MS+W_0 = M\MP(S+w_0\MP).
    \label{eq:model_I_KW_S}
\end{align}

With the bosonic part of the superfields $\Phi=(\phi+\ii\chi)/\sqrt2$ and $S=(s+\ii\sigma)/\sqrt2$, the scalar background along $\chi=\sigma=0$ in terms of the quantities
\begin{align}
    Y & = 1+ \dfrac{\mu^2\phi^2}{2M^2\MP^2}, \quad
    \mathcal{A}   = 1+\dfrac{\mu^2}{M^2\MP^2} \dfrac{s^2(Y-2)}{2Y^3}, \quad
    \mathcal{B}   = -\dfrac{\mu^2}{M^2\MP^2} \dfrac{\phi s}{2Y^2} \nonumber \\
    \mathcal{C} & = \dfrac{1}{Y} - \dfrac{2s^2}{\Lambda^2},\quad
    \mathcal{D}   = \dfrac{1}{Y} - \dfrac{s^2}{\Lambda^2},\quad
    \mathcal{Z}  = \dfrac{s}{\sqrt{2}}+w_0\MP,\quad  \mathrm{and}\quad  \mathcal{T}  = \dfrac{s\mathcal{Z}}{\sqrt{2}\MP^2}
\end{align}
can be found from \Cref{eq:VF}:
\begin{align}
    V(\phi,s)& = M^2\MP^2 \exp\left( \dfrac{s^2}{2\MP^2Y}-\dfrac{s^4}{4\MP^2\Lambda^2} \right)  \left[ \dfrac{\mathcal{A}(1+\mathcal{D}\mathcal{T})^2 - \mathcal{B}^2\left(2\mathcal{T}+\dfrac{\mathcal{T}^2}{Y}\right)}
    {\mathcal{A}\mathcal{C}-\mathcal{B}^2} -3\dfrac{\mathcal{Z}^2}{\MP^2}\right]\,.
    \label{eq:completeV}
\end{align}
The gravitino mass function is given by \Cref{eq:gravitino-mass}: 
\begin{align}
    \mgrav=\left|\exp\left( \dfrac{s^2}{4\MP^2Y}-\dfrac{s^4}{8\MP^2\Lambda^2} \right)\dfrac{M}{\MP}\left( \dfrac{s}{\sqrt{2}}+w_0\MP\right)\right| \,.
    \label{eq:completegravmass}
\end{align}

\subsection{Model I: inflation with a strongly stabilized supersymmetry-breaking field}
\label{subsec:example-modelI}
In Model~I we take $\Lambda\ll\MP$, so the quartic K\"ahler term makes $S$ heavy and holds it at its minimum, $\langle s\rangle\simeq\Lambda^2/(\sqrt6\,\MP)$, which vanishes in the limit $\Lambda\to0$. At $s=0$, $\mathcal A=1$, $\mathcal B=0$, $\mathcal C=\mathcal D=1/Y$, $\mathcal Z=w_0\MP$ and $\mathcal T=0$, and the potential is
\begin{equation}
    V(\phi)
    =\frac{1}{2}\mu^2\phi^2+\MP^2M^2(1-3w_0^2).
    \label{eq:model_I_V}
\end{equation}
A Minkowski vacuum at $\Phi=0$ requires $w_0=1/\sqrt3$, up to corrections of order $\Lambda^2/\MP^2$~\cite{Dudas:2021njv}, and the potential is then that of quadratic inflation,
\begin{equation}
    V(\phi)=\frac{1}{2}\mu^2\phi^2.
\end{equation}
Along $s=0$ the gravitino mass is constant, $\mgrav=M/\sqrt3$, so $\dot m=0$ and $A_2=0$.

The F-term points along $S$, with $|F|^2=V+3\MP^2\mgrav^2=\frac12\mu^2\phi^2+M^2\MP^2$, so the inflaton breaks supersymmetry only through its velocity. In the vacuum the goldstino is the $S$ fermion and the uneaten fermion $\tilde\xi$ is the $\Phi$ fermion, with
\begin{equation}
  m_{\tilde\xi}=\frac{\mgrav}{1-\mu^2\langle s\rangle^2/(2M^2\MP^2)}\simeq\mgrav.
  \label{eq:model_I-fermion-masses}
\end{equation}
The stabilizer is heavy, $m_S^2\simeq12\mgrav^2\MP^2/\Lambda^2$ in the vacuum and larger during inflation, and it follows its minimum adiabatically~\cite{Dudas:2012wi}.

To follow the production through reheating, we let the inflaton decay perturbatively at a constant rate $\Gamma$ into radiation. Treating both as fluids, the energy densities obey~\cite{Kolb:1990vq}
\begin{equation}
  \dot\rho_\phi+3H\rho_\phi=-\Gamma\rho_\phi,
  \qquad
  \dot\rho_r+4H\rho_r=\Gamma\rho_\phi,
  \qquad
  3\MP^2H^2=\rho_\phi+\rho_r.
  \label{eq:model_I_background}
\end{equation}
The fermion production depends on the oscillation of the inflaton, so we evolve the field itself, $\ddot\phi+(3H+\Gamma)\dot\phi+\mu^2\phi=0$, with $\rho_\phi=\frac12\dot\phi^2+\frac12\mu^2\phi^2$; averaged over the oscillations, it reproduces the first equation. We choose $\Gamma = 10^{-2}\mu$ for which $H(a_{\rm RH})\simeq\Gamma$ at $a_{\rm RH}/a_{\rm e}=15.5$. The reheating temperature, defined by $3\MP^2\Gamma^2=(\pi^2/30)\,g_*T_{\rm RH}^4$, is then
\begin{equation}
  T_{\rm RH}=\left(\frac{90}{\pi^2g_*}\right)^{1/4}(\Gamma\MP)^{1/2}
  \simeq0.05\left(\frac{106.75}{g_*}\right)^{1/4}(\mu\MP)^{1/2}.
  \label{eq:model_I_TRH}
\end{equation}
For $\Gamma=0$ these are the equations of quadratic inflation. The radiation enters the mode equations only through $H$, as described in \Cref{subsec:physical-fermions}. 

\subsubsection{Bosonic mode equations}
Since $m_S\sim\mgrav\MP/\Lambda$ is far above $H$ and $\mu$, we integrate out the scalars of $S$. The remaining fields have canonical kinetic terms,
\begin{equation}
  e^{-1}\mathcal L^{\rm reduced}_{B,\rm kin}=\frac12(\partial\phi)^2+\frac12(\partial\chi)^2,
  \label{eq:reduced_bosonic_kinetic_Lagrangian}
\end{equation}
and a flat field space. As in \Cref{sec:scalars}, the real and imaginary fluctuations decouple. The rescaled fluctuation $a\,\delta\chi$ of the spectator $\chi$ has modes $\chi_k$ obeying
\begin{equation}
  \chi_k''+\left(k^2+a^2m_\chi^2-\frac{a''}{a}\right)\chi_k=0,
  \label{eq:bosonic_mode_eqn_for_chi}
\end{equation}
with
\begin{equation}
  m_\chi^2(t)=\cM^\chi{}_\chi=\frac{\partial^2V}{\partial\chi^2}\bigg|_{\chi=s=\sigma=0}
  =\mu^2\left(1+\frac{\phi^2}{\MP^2}\right)+\frac{4M^2}{3}.
\end{equation}

\subsubsection{Fermionic mode equations}
The transverse gravitino obeys \Cref{eq:sh-transverse-modes} with the constant mass $m=M/\sqrt3$. To leading order in $\Lambda/\MP$, the coefficients of the helicity-$\frac12$ system \Cref{eq:half-modes-N2} are
\begin{align}
    A_1&=\frac{v^2-|F|^2}{v^2+|F|^2}=\frac{p-M^2\MP^2}{\rho+M^2\MP^2},
    \\
    A_2&=0,
    \\
    \Delta&=-\frac{2|F|v}{v^2+|F|^2},\\
    \mathsf M_2 & =\diag(m_\ell,m_\Upsilon) = b \mathbf{1}_2, \quad b = \frac{1+3A_1}{2}m,
    \label{eq:fermion-coefficients}
\end{align}
where $v=\dot\phi/\sqrt2$ and $\rho$ and $p$ are the energy density and pressure of the inflaton. The mass matrix is proportional to the identity because $\sum_aM_{aa}=m$ along the inflaton trajectory, so $m_\Upsilon=m_\ell$. With $A_2=0$, the sum rule reads $A_1^2+\Delta^2=1$, and the sound speed is~\cite{Dudas:2021njv}
\begin{equation}
  c_s^2=A_1^2=1-\Delta^2
  =\left(\frac{\frac12\dot\phi^2-\frac12\mu^2\phi^2-M^2\MP^2}{\frac12\dot\phi^2+\frac12\mu^2\phi^2+M^2\MP^2}\right)^2.
  \label{eq:ex-cs}
\end{equation}
It vanishes where $p=M^2\MP^2$. Since $p\leq\rho=3\MP^2H^2$, with equality when the inflaton crosses zero, this requires $H\geq\mgrav$ at a zero crossing, so for a light gravitino $c_s$ vanishes during the first oscillations.

Equation~(\ref{eq:half-modes-N2}) then takes the form
\begin{equation}
  \ii\frac{\dd}{\dd\eta}
  \begin{pmatrix}
    U_A\\U_B
  \end{pmatrix}
  =
  \mathcal H_k
  \begin{pmatrix}
    U_A\\U_B
  \end{pmatrix},
  \qquad
  \mathcal H_k=
  \begin{pmatrix}
    ab\,\1_2 & -k(A_1\1_2+\ii\Delta\sigma_1)\\
    -k(A_1\1_2-\ii\Delta\sigma_1) & -ab\,\1_2
  \end{pmatrix},
  \label{eq:model_I_half_modes}
\end{equation}
with $\sigma_1$ the first Pauli matrix. Because the mass term is proportional to the identity and the gradient matrix is unitary, $\mathcal H_k^2=(k^2+a^2b^2)\1_4$, so the energies are $\pm\omega_k=\pm(k^2+a^2b^2)^{1/2}$, each twofold degenerate. They do not depend on $\Delta$, and the zeros of $c_s$ leave no trace in them: production comes from the rotation of the eigenvectors (\Cref{subsec:cgpp-fermions}).

For comparison, we also switch off the mixing by setting $\Delta=0$, which mimics the orthogonal constraint of Ref.~\cite{Kolb:2021xfn}. The two species then decouple, each obeying the same equation
\begin{equation}
  \mathcal H_k^{\Delta=0}=
  \begin{pmatrix}
    ab & -kA_1\\
    -kA_1 & -ab
  \end{pmatrix},
  \label{eq:Model_I_without_mixing_Hamiltonian}
\end{equation}
whose gradient entry vanishes together with $c_s$.

\subsubsection{Numerical results}
\begin{figure}[t!]
  \centering
  \includegraphics[width=\linewidth]{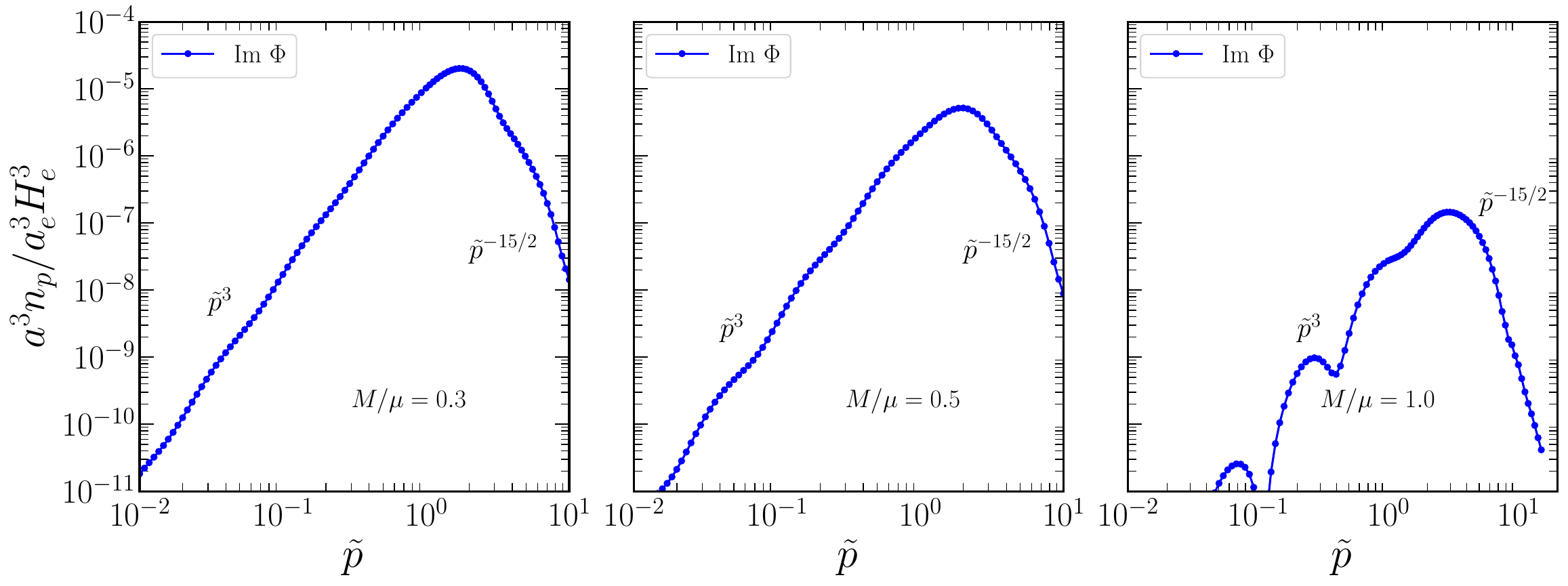}
  \caption{Spectra of the sinflaton ${\rm Im}\,\Phi$ in Model~I for the indicated values of $M/\mu$, with the low- and high-$\tilde p$ scalings indicated. For $M/\mu=1.0$ the low-$\tilde p$ spectrum oscillates in $\ln\tilde p$, and the $\tilde p^3$ scaling refers to its envelope. The scalars of $S$ are strongly stabilized, and their production is negligible.}  
  \label{fig:model_I_B-spectra}
\end{figure}

\begin{figure}[t!]
  \centering
 \includegraphics[width=.95\linewidth]{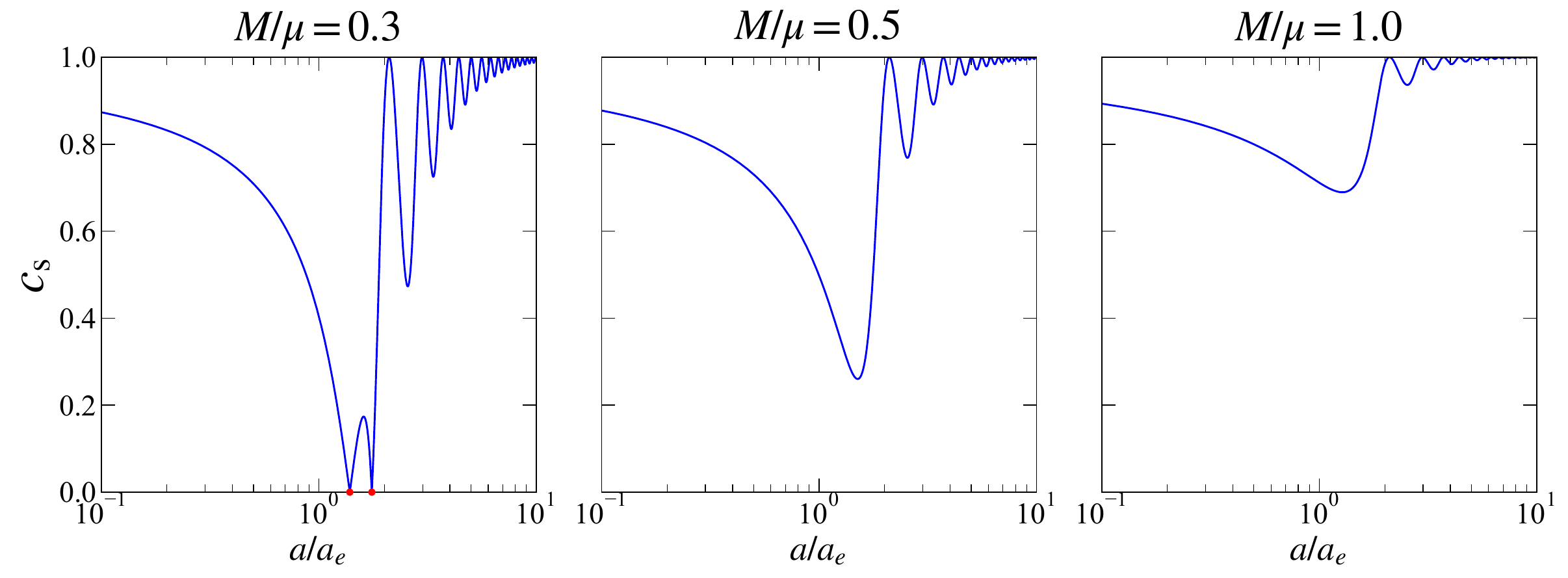}
  \includegraphics[width=.95\linewidth]{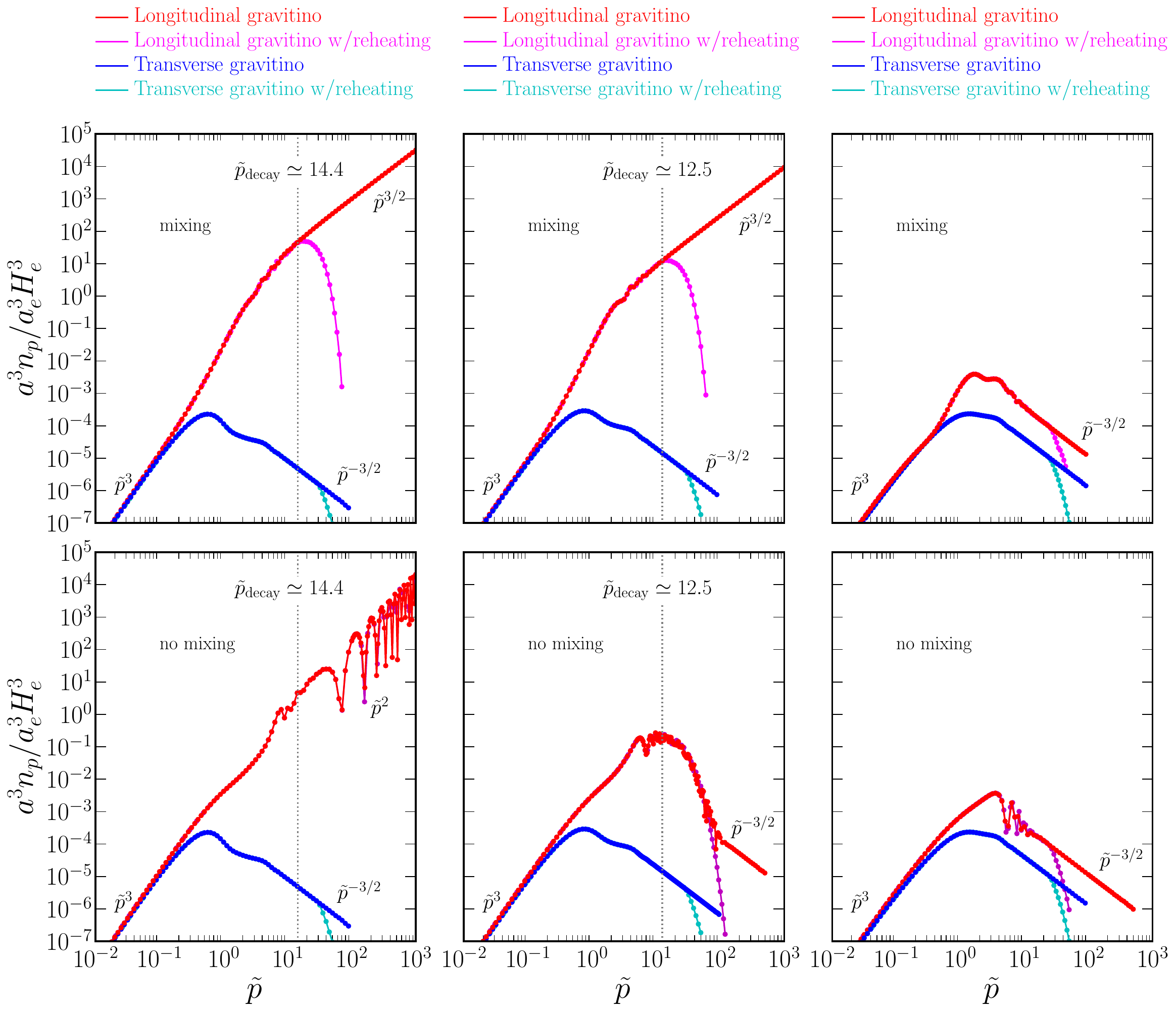}
  \caption{Sound speeds (top row) and fermion spectra for Model~I for the indicated values of $M/\mu$, with mixing (middle row) and without mixing (bottom row). \Cref{eq:model_I_half_modes} is symmetric under exchanging the two helicity-$\frac12$ fields, so the matter-fermion spectra equal the longitudinal ones and are not shown. The scaling of the spectra with $\tilde p$ in the low-$\tilde p$ and high-$\tilde p$ regions is indicated. The effect of reheating (RH) using $a_{\rm RH}/a_{\rm e}=15.5$ and  Table~\ref{tab:model_I_benchmark} in \Cref{eq:model_I_background} is shown in pink for $M/\mu=0.3$, and $0.5$. For $M/\mu=1$ the inflaton decay into a longitudinal gravitino and a matter fermion is closed.}
  \label{fig:model_I-spectra}
\end{figure}

We consider three values of $M/\mu$ in Table~\ref{tab:model_I_benchmark}. Starting on the valley at $\phi_i=10.0\MP$ with the slow-roll velocity, all three models have $25$--$26$ $e$-folds of inflation, which ends at $\epsilon=1$, where we set $a/a_e=1$. Momenta are given as $\tilde{p}=p/(a_e H_e)$.  The results are summarized in Table~\ref{tab:model_I_UV_tails} and Figs.~\ref{fig:model_I_B-spectra} and \ref{fig:model_I-spectra}.\footnote{In all figures $a^3n_p/a_e^3H_e^3$ is the spectral density per helicity.}

The spectra of ${\rm Im}\,\Phi$ in \Cref{fig:model_I_B-spectra} grow as $\tilde p^3$ at low $\tilde p$, where the occupation is constant, peak near $\tilde p\simeq2$, and fall as $\tilde p^{-15/2}$ above the peak. During inflation ${\rm Im}\,\Phi$ is heavier than $3H/2$, so its super-horizon modes keep oscillating with frequency $\nu=(m^2/H^2-9/4)^{1/2}$ per $e$-fold, and the production during inflation interferes with the production at its end, with period $\pi/\nu$ in $\ln\tilde p$. For $M/\mu=1.0$, where ${\rm Im}\,\Phi$ is heaviest in the vacuum and the production at the end of inflation is weakest, the two are comparable and the low-$\tilde p$ spectrum oscillates. For the lighter cases the production at the end of inflation dominates and the oscillations are not visible.

\begin{table}[t!]
  \centering
  \small
  \setlength{\tabcolsep}{5pt}
  \begin{tabular}{cccccccc}
    \toprule
    $M/\mu$ & $m_{3/2}$ & $m_{\tilde{\xi}}$ & $m_{\Ree{\Phi}}$ & $m_{\IIm{\Phi}}$ & $m_{\Ree{S}}$ & $m_{\IIm {S}}$ & $H_e$\\
    \midrule
    $0.3$ & $0.1732$ & $0.1732$ &  $1$ & $1.0583$ & $0.6 \MP/\Lambda$ & $0.6 \MP/\Lambda$ & $0.5047$\\
    $0.5$ & $0.2887$ & $0.2887$ & $1$ & $1.1547$ & $\MP/\Lambda$ & $\MP/\Lambda$ & $0.5047$\\
    $1.0$ & $0.5774$ & $0.5774$ & $1$ & $1.5275$ & $2\MP/\Lambda$ & $2\MP/\Lambda$ & $0.5047$\\
    \bottomrule
  \end{tabular}
  \caption{The three choices of parameters for Model I. Masses and $H_e$ are in units of $\mu$.}
\label{tab:model_I_benchmark}
\end{table}

\begin{table}[h!]
  \centering
  \small
  \setlength{\tabcolsep}{5pt}
  \begin{tabular}{cccc}
    \toprule
    $M/\mu$ & Zeros of $c_s$ & Mixing & large-$\tilde{p}$  power law\\
    \midrule
    $0.3$ & $2$ & with &  $\tilde{p}^{3/2}$\\
    $0.3$ & $2$  & without & $\tilde{p}^{2}$ with oscillations\\
    $0.5$ & $0$ & with & $\tilde{p}^{3/2}$ \\
    $0.5$ & $0$  & without & $\tilde{p}^{-3/2}$\\
    $1.0$ & $0$ & with & $\tilde{p}^{-3/2}$ \\
    $1.0$ & $0$  & without & $\tilde{p}^{-3/2}$\\
    \bottomrule
  \end{tabular}
  \caption{The ultraviolet scalings of the longitudinal gravitino and the matter fermion spectra.}
  \label{tab:model_I_UV_tails}
\end{table}

The fermion spectra in \Cref{fig:model_I-spectra} separate the role of the mixing from that of the zeros of $c_s$. For $M/\mu=0.3$, $c_s$ vanishes twice near the first zero crossing of the inflaton. With mixing, the spectra rise as $\tilde p^{3/2}$, and the zeros leave no trace. Without mixing, they rise as $\tilde p^2$ with oscillations, which is the catastrophic production (\Cref{subsec:model_I_analytic}). For $M/\mu=0.5$, $c_s$ stays above $0.27$. With mixing the spectra still rise as $\tilde p^{3/2}$, while without mixing they turn over and fall as $\tilde p^{-3/2}$. The rising tail is therefore produced by the mixing itself, not by a small $c_s$. For $M/\mu=1.0$, both spectra fall as $\tilde p^{-3/2}$.

\begin{figure}[t]
  \centering
  \includegraphics[width=0.75\linewidth]{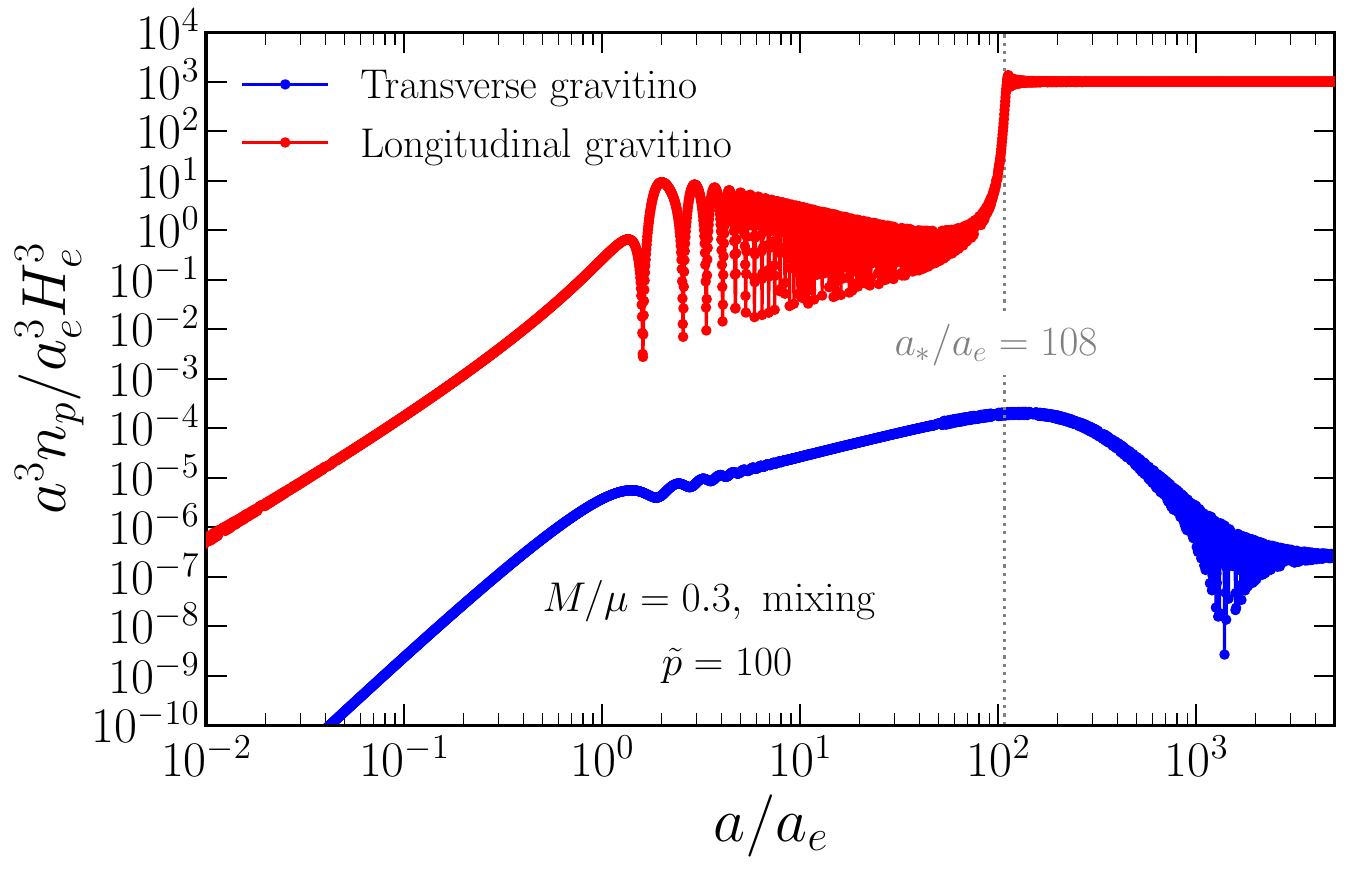}
  \caption{Time evolution of the fermion occupation spectra in Model I with mixing for $\tilde p=100$ and $M/\mu=0.3$. The vertical dotted line marks the expected position of the resonance at $a/a_e=108$. The spectrum for the matter fermion is identical to the spectrum for the longitudinal gravitino. 
  }
  \label{fig:model_I_resonance}
\end{figure}


The $\tilde{p}^{3/2}$ tails come from the decay of the inflaton into a longitudinal gravitino and a matter fermion, which requires the gradient mixing and is open for $2\mgrav<\mu$, that is, $M/\mu<\sqrt3/2$. Each product carries energy $\mu/2$, so a mode of comoving momentum $p$ is produced when it passes through the resonance at
\begin{equation}
    \label{eq:model_I_resonance}
    \frac{a_*}{a_e} = \frac{\tilde{p}H_e}{\sqrt{\mu^2/4-\mgrav^2}},
\end{equation}
as shown for $\tilde p= 100 $ in \Cref{fig:model_I_resonance}. The comoving number of inflaton quanta is constant before reheating, so the yield per logarithmic momentum interval is proportional to $1/H(a_*)\propto a_*^{3/2}\propto\tilde p^{3/2}$. The larger-$\tilde{p}$ modes encounter the resonance at later times, and with reheating those that reach it after the inflaton has decayed, $\tilde p\gtrsim\tilde p_{\rm decay}$, where 
\begin{align}
\tilde p_{\rm decay}=\frac{a_\mathrm{RH}}{a_e} \frac{\sqrt{\mu^2/4-\mgrav^2}}{H_e} \, ,
\end{align}
are not produced, so the spectrum turns over. Without mixing, or for $M/\mu=1.0$, where the decay is kinematically closed, the tail comes from inflaton pair annihilation and falls as $\tilde p^{-3/2}$.

\subsubsection{Analytical understanding}
\label{subsec:model_I_analytic}
Without mixing, the longitudinal gravitino obeys \Cref{eq:model_I_half_modes,eq:Model_I_without_mixing_Hamiltonian}. Its production at a single zero of the sound speed was computed in Ref.~\cite{Hashiba:2022bzi} with the Stokes phenomenon. Since $A_2=0$, $c_s=|A_1|$, and a zero of $c_s$ is a simple zero of $A_1$, where the gradient entry $-kA_1$ changes sign. Across such a zero, the coefficients of the instantaneous expansion are related by
\begin{equation}
  \begin{pmatrix}
    \tilde\alpha_k^{\ell,\rm after}\\[1ex]
    \tilde\beta_k^{\ell,\rm after}
  \end{pmatrix}
  =T_k
  \begin{pmatrix}
    \tilde\alpha_k^{\ell,\rm before}\\[1ex]
    \tilde\beta_k^{\ell,\rm before}
  \end{pmatrix},
\end{equation}
where $T_k$ is the connection matrix, given by
\begin{equation}
    T_k \simeq 
    \begin{pmatrix}
        \sqrt{1-e^{-2\Psi_k}} & -\ii e^{i\vartheta_k} e^{-\Psi_k}\\[1ex] 
        -\ii e^{-i\vartheta_k} e^{-\Psi_k}
         & \sqrt{1-e^{-2\Psi_k}}
    \end{pmatrix}, \quad \Psi_k=\ii \int_{\eta_c}^{\eta_c^*} \omega_k \,\dd\eta \, .
\end{equation}
Here, $\eta_c$ and $\eta_c^*$ are the turning points, $\omega_k(\eta_c)=0$ with ${\rm Im}\,\eta_c>0$, and $\vartheta_k$ is a phase. For \Cref{eq:Model_I_without_mixing_Hamiltonian}, $\omega_k=(k^2A_1^2+a^2b^2)^{1/2}$, and at a zero $\eta_i$ of $A_1$, where $b=m/2$, large $k$ gives, using $k=a_{\rm e}\He\,\tilde p$,
\begin{equation}
  \Psi_k\simeq\frac{\pi a_i^2b_i^2}{2a_{\rm e}\He\,\tilde p\,|A_1'(\eta_i)|}\equiv\frac{C_i}{2\tilde p},
  \qquad
  C_i=\frac{\pi a_i^2m^2}{4a_{\rm e}\He|A_1'(\eta_i)|},
\end{equation}
where $C_i$ does not depend on $\tilde p$.
We denote the transition probability between the positive-frequency and negative-frequency branches at $\eta=\eta_i$ by
\begin{equation}
    \mathcal{P}_{i,k} \equiv e^{-2\Psi_k} \simeq 1-\frac{C_i}{\tilde{p}} + \mathcal{O}(\tilde{p}^{-2}).
\end{equation}

\begin{figure}[t]
  \centering
  \includegraphics[width=0.75\linewidth]{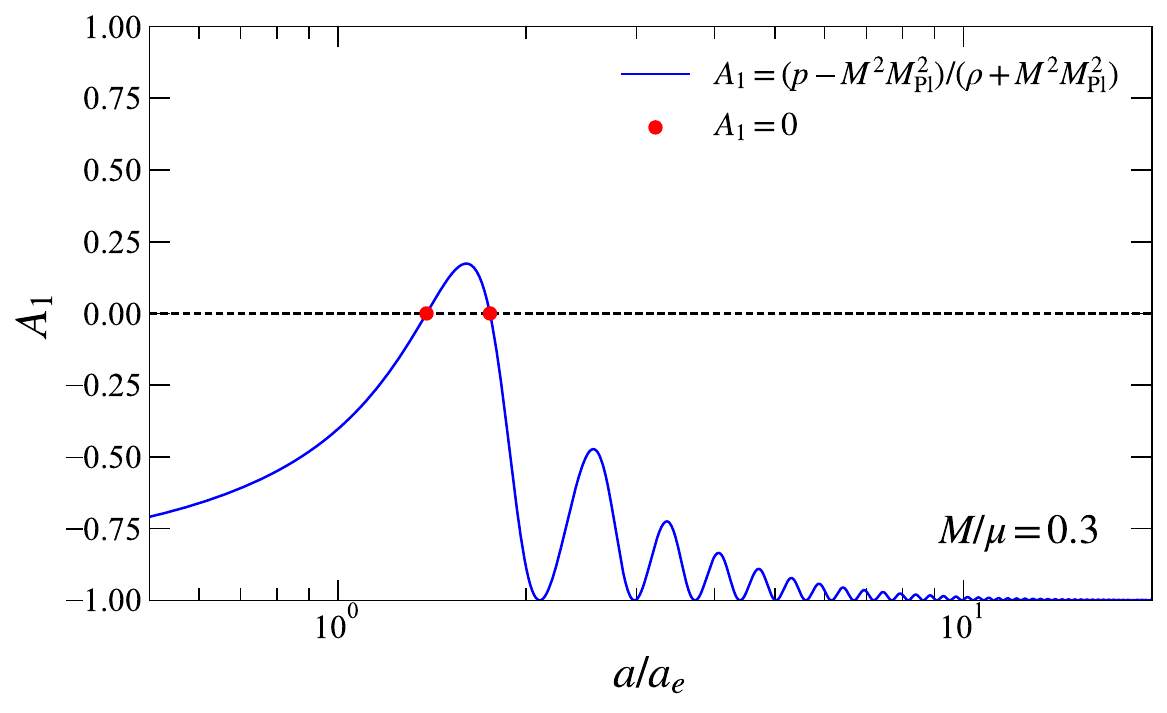}
  \caption{Time evolution of $A_1$ for $M/\mu=0.3$ in Model I. The red dots mark the points where $A_1=0$, corresponding to $p=M^2\MP^2$.}
  \label{fig:model_I_A1}
\end{figure}


For $M/\mu=0.3$, $A_1$ has two simple zeros (\Cref{fig:model_I_A1}). At large $k$ the production happens at these zeros, and the evolution between them is adiabatic. Starting from $(\tilde\alpha_k^\ell,\tilde\beta_k^\ell)=(1,0)$ and up to irrelevant phases before the first zero and after the second,
\begin{equation}
  \begin{pmatrix}
    \alpha_k^{\ell,\rm out}\\[1ex]
    \beta_k^{\ell,\rm out}
  \end{pmatrix}
  =T_{2,k}D_kT_{1,k}
  \begin{pmatrix}
    1\\[1ex]
    0
  \end{pmatrix},
  \qquad
  D_k=\diag\left(e^{-\ii\theta_k},e^{\ii\theta_k}\right),
\end{equation}
where $T_{1,k}$ and $T_{2,k}$ are the connection matrices at the two zeros and $\theta_k=\int_{\eta_1}^{\eta_2}\omega_k\,\dd\eta$ is the phase accumulated between them. This gives
\begin{equation}
  \beta_k^{\ell,\rm out}\simeq-\frac{\ii}{\sqrt{\tilde p}}\left(\sqrt{C_1}\,e^{-\ii(\theta_k+\vartheta_2)}+\sqrt{C_2}\,e^{\ii(\theta_k-\vartheta_1)}\right),
\end{equation}
and, with $g=2$ in \Cref{eq:cgpp-number}, the spectrum of the longitudinal gravitino is 
\begin{equation}
  \frac{a^3n_p^\ell}{a_{\rm e}^3\He^3}
  =g\frac{\tilde p^3}{2\pi^2}|\beta_p^{\ell,\rm out}|^2
  =g\frac{\tilde p^2}{2\pi^2}\left[C_1+C_2+2\sqrt{C_1C_2}\cos\delta_p\right],
  \qquad
  \delta_p=2\theta_p+\vartheta_2-\vartheta_1.
  \label{eq:model_I_analytical_understanding}
\end{equation}
The envelope grows as $\tilde p^2$, and the cosine produces the oscillations of the ultraviolet tail. A single zero would instead give $|\beta_k|^2\to1$ and a $\tilde p^3$ spectrum, the case treated in Ref.~\cite{Hashiba:2022bzi}. With two zeros, the second switch nearly undoes the first and leaves $|\beta_k|^2\propto1/\tilde p$.

More generally, $A_1\to-1$ both during inflation and in the vacuum, so it has an even number of simple zeros. A mode ends on the negative-energy branch only if it fails to switch at an odd number of them, so at leading order $|\beta_k|^2\propto1/\tilde p$ and $a^3n_p\propto\tilde p^2$ for any number of zeros, with oscillations from the interference between the transitions. Reheating does not change this. With mixing it cuts off the $\tilde p^{3/2}$ tail by ending the inflaton decays, but without mixing the $\tilde p^2$ growth is set at the zeros of $c_s$ during the first oscillation, long before $a_{\rm RH}$ (\Cref{fig:model_I-spectra}).

With mixing, reheating also fixes the gravitino yield. Below $\tilde p_{\rm decay}$ the spectrum follows the decay tail, $a^3n_p^\ell\simeq g\mathcal N_\ell\,a_{\rm e}^3\He^3\,\tilde p^{3/2}$, with a constant amplitude $\mathcal N_\ell$ that we read off from the numerical spectra, and it falls above $\tilde p_{\rm decay}$. The integral in \Cref{eq:cgpp-number} is therefore dominated by $\tilde p\simeq\tilde p_{\rm decay}$. With $a_{\rm RH}\simeq a_{\rm e}(\He/\Gamma)^{2/3}$ in \Cref{eq:model_I_resonance},
\begin{equation}
  \tilde p_{\rm decay}\simeq\left(\frac{\He}{\Gamma}\right)^{2/3}\frac{(\mu^2/4-\mgrav^2)^{1/2}}{\He},
\end{equation}
and therefore taking $g=2$
\begin{equation}
  \frac{a^3n_\ell}{a_{\rm e}^3\He^3}
  \simeq \frac43\,\mathcal N_\ell\,\tilde p_{\rm decay}^{3/2}(a_{\rm RH})
  \simeq \frac43\,\mathcal N_\ell\,\frac{(\mu^2/4-\mgrav^2)^{3/4}}{\He^{1/2}\,\Gamma}
  =\frac43\,\mathcal N_\ell\left(\frac{90}{\pi^2g_*}\right)^{1/2}\frac{\MP\,(\mu^2/4-\mgrav^2)^{3/4}}{\He^{1/2}\,T_{\rm RH}^2}.
  \label{eq:model_I_yield}
\end{equation}
The yield grows as $1/\Gamma\propto T_{\rm RH}^{-2}$, because the condensate keeps decaying into gravitinos until it has decayed into radiation: a fraction $\Gamma_{\phi\to\psi_\ell\tilde\xi}/\Gamma$ of the inflaton quanta ends in gravitino--matter-fermion pairs, and the matter fermion has the same yield. For $M/\mu=0.3$ the tail in \Cref{fig:model_I-spectra} gives $\mathcal N_\ell\simeq1$, and $a_{\rm RH}/a_{\rm e}=15.5$ gives $a^3n_\ell\simeq40\,a_{\rm e}^3\He^3$. Through \Cref{eq:cgpp-relic}, the abundance of a stable species produced this way scales as $T_{\rm RH}^{-1}$. For small $T_{\rm RH}$ the number density would be unacceptably large.

We do not explicitly show the effects of reheating for Models II and III, but the same considerations would apply.


\subsection{Model II: inflation with a weakly stabilized supersymmetry-breaking field}
\label{subsec:example-model1}
Model~II is a weakly stabilized extension of the slow-gravitino model~\cite{Kolb:2021xfn,Dudas:2021njv}. The K\"ahler potential and superpotential are those of Model~I, \Cref{eq:model_I_KW_P,eq:model_I_KW_S}, but with $\Lambda=\MP$. The scalar potential is \Cref{eq:completeV} and the gravitino mass is \Cref{eq:completegravmass}.\footnote{As in Refs.~\cite{McDonough:2016der,Kolb:2021xfn,Dudas:2021njv}, we take $K$ as exact. Its expansion in $|\Phi|^2$ converges only for $\phi<\sqrt2\,M\MP/\mu$, so at larger $\phi$ the model is defined by the resummed form $1/Y$ rather than by a truncated series.} Requiring $V=0$ and $\partial_sV=0$ at $\Phi=0$ gives $\langle s\rangle=0.24928\,\MP$ and $W_0=0.51076\,M\MP^2$, independently of $\mu/M$. In the vacuum the F-term points along $S$, so the goldstino is the $S$ fermion and the uneaten fermion $\tilde\xi$ is the $\Phi$ fermion, with $m_{\tilde\xi}$ given by \Cref{eq:model_I-fermion-masses}.

At $\Lambda=\MP$, the stabilizer is only somewhat heavier than the inflaton and responds to it dynamically. We consider two values of $M/\mu$ in Table~\ref{tab:ex-benchmarks}. The vacuum value of $s$ shifts all masses away from $\mu$. Starting on the valley at $\phi_i=6.61\MP$ with the slow-roll velocity, each case has $11$--$12$ $e$-folds of inflation. 

\begin{table}[h!]
  \centering
  \small
  \setlength{\tabcolsep}{5pt}
  \begin{tabular}{cccccccccc}
    \toprule
    & $M/\mu$ & $\mgrav$ & $m_{\tilde\xi}$ & $m_{\Ree\Phi}$ & $m_{\IIm\Phi}$
    & $m_{\Ree S}$ & $m_{\IIm S}$ & $H_{\rm e}$ & $c_{s,\min}$ $(\text{@}\,a/a_{\rm e})$\\
    \midrule
    Model IIa & $0.5$ & $0.3487$ & $0.3982$ & $1.327$ & $1.773$ & $1.793$ & $1.272$ & $0.492$ & $0.33$ $(1.40)$\\
    Model IIb & $1$   & $0.6975$ & $0.7198$ & $1.199$ & $2.030$ & $3.586$ & $2.544$ & $0.502$ & $0.73$ $(1.12)$\\
    \bottomrule
  \end{tabular}
  \caption{The two choices of parameters in Model II  with $\Lambda=\MP$. Masses and $H_{\rm e}$
  are in units of $\mu$. The last column gives the smallest sound speed after
  inflation.}
  \label{tab:ex-benchmarks}
\end{table}

\begin{figure}[t]
  \centering
  \includegraphics[width=0.98\linewidth]{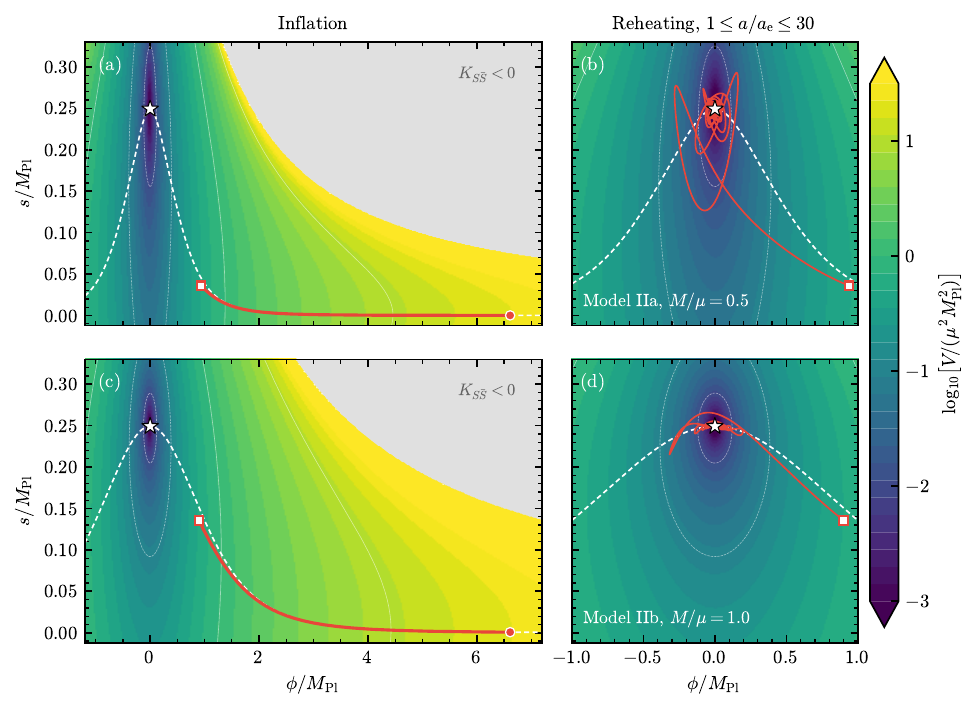}
  \caption{Background on the real slice for Model~IIa (top) and Model~IIb (bottom), with $\phi$ and $s$ in units of $\MP$ and the potential in units of $\mu^2\MP^2$. (a, c) The inflationary trajectory (red) from $\phi_i$ (circle) to the end of inflation (square), and the $\phi$-dependent minimum of $s$ (white dashed). The gray region has $K_{S\bar S}\le0$. (b, d) The first oscillations during reheating, $1\le a/a_{\rm e}\le30$. The white star marks the vacuum.}
  \label{fig:ex-fields}
\end{figure}

During inflation $s$ follows its $\phi$-dependent minimum~\cite{Dudas:2021njv}, 
\begin{equation}
  \langle s\rangle_\phi=\frac{\Lambda^2/\MP}{\sqrt6\left(1+\mu^2\phi^2/2M^2\MP^2\right)^2}
  +O\left(\frac{\Lambda^4}{\MP^3}\right),
  \label{eq:ex-valley}
\end{equation}
which stays near zero for $\phi/\MP\gg M/\mu$ and reaches $\langle s\rangle$ only once $\phi/\MP\lesssim M/\mu$. The exact minimum at $\Lambda=\MP$ behaves the same way. At the end of inflation, $\phi_{\rm e}/\MP=0.94$ and $0.90$, $s/\MP$ is still at $0.036$ and $0.136$, and the first zero crossing of the inflaton moves the minimum by $\Delta s/\MP\simeq0.2$ and $0.1$ within a fraction of an oscillation. In Model IIa, with $m_{\Ree S}/m_{\Ree\Phi}=1.35$, $s$ cannot follow and is left oscillating about $\langle s\rangle$ with a large amplitude (Fig.~\ref{fig:ex-fields}). In Model IIb the shift is smaller and $S$ heavier, $m_{\Ree S}/m_{\Ree\Phi}=3.0$, so $s$ stays close to its minimum (\Cref{fig:ex-fields}d). Afterwards both fields oscillate, $\phi\simeq\phi_0\cos(m_{\Ree\Phi}t)$ and $s-\langle s\rangle\simeq s_0\cos(m_{\Ree S}t)$, with $\phi_0,s_0\propto a^{-3/2}$ and $s_0\simeq0.3\,\phi_0$ in Model~IIa and $0.03\,\phi_0$ in Model~IIb. The free oscillation of $s$ is a stabilizer condensate, which decays perturbatively, as in the Polonyi problem~\cite{Coughlan:1983ci,Ellis:1986zt}.

\begin{figure}[t]
  \centering
  \includegraphics[width=\linewidth]{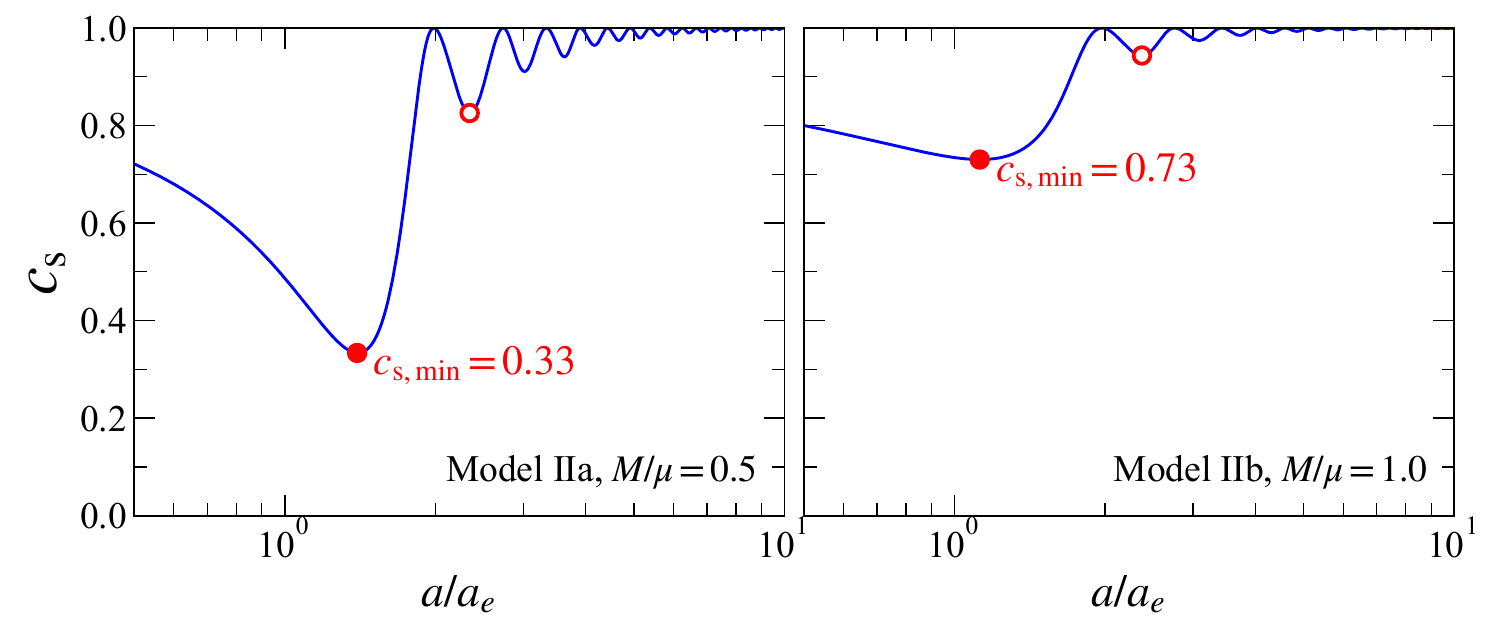}
  \caption{The sound speed $c_s$ for Model~IIa and Model~IIb. Filled and open red dots mark the deepest and second-deepest minima.   
  }
  \label{fig:ex-cs}
\end{figure}

At $\Lambda=\MP$ the displacement and motion of $s$ give a nonzero inflaton F-term and $\dot m\neq0$, which lift the minima to $c_{s,\min}=0.33$ at $a/a_{\rm e}=1.40$ in Model IIa and $0.73$ at $a/a_{\rm e}=1.12$ in Model IIb (Fig.~\ref{fig:ex-cs}). Neither case comes close to $c_s=0$.\footnote{With a nilpotent stabilizer and an orthogonally constrained inflaton, as in Ref.~\cite{Kolb:2021xfn}, the longitudinal gravitino has no matter fermion to mix with, and a vanishing $c_s$ leads to catastrophic production.}

After inflation the oscillating inflaton and stabilizer produce particles as in perturbative reheating~\cite{Kofman:1994rk,Shtanov:1994ce,Kofman:1997yn}. A field oscillating at frequency $\omega$ can decay into a pair of masses $m_i$ and $m_j$ if $\omega>m_i+m_j$, and annihilate into it if $2\omega>m_i+m_j$. The model is invariant under $\Phi\to-\Phi$, under which the inflaton and its fermion $\tilde\xi$ are odd and $S$ is even. A single inflaton quantum can therefore only produce a pair with one odd member, such as $\psi_\ell\tilde\xi$, whereas two inflaton quanta or one stabilizer quantum produce pairs of even parity. In Model IIa this allows the inflaton decay into $\psi_\ell\tilde\xi$, stabilizer decays into $\psi\psi$ and $\tilde\xi\tilde\xi$, and inflaton annihilation into $\psi\psi$, $\tilde\xi\tilde\xi$ and $\sigma\sigma$ (Table \ref{tab:ex-benchmarks}). In Model~IIb the inflaton decay and the annihilation into $\sigma\sigma$ are closed, and the stabilizer can also decay into inflaton pairs, which depletes its condensate. None of these processes produces $\chi$ pairs.

A channel produces particles at a fixed physical momentum $p_*$, so by the time $a$ it has filled the spectrum only up to
\begin{equation}
  \tilde p_{\rm edge}=\frac{a}{a_{\rm e}}\,\frac{p_*}{H_{\rm e}},
  \label{eq:ex-edges}
\end{equation}
with lowest decay edges $p_*/H_{\rm e}=1.1$ in Model IIa (inflaton) and $3.3$ in Model IIb (stabilizer). Below the edge, $\tilde p\propto a$ at production, so the spectrum traces the yield per $e$-fold. In the late perturbative regime this grows as $\Gamma/H\propto a^{3/2}$ for a decay and falls as $a^{-3/2}$ for an annihilation, whose rate scales as $\phi_0^4$, giving
\begin{equation}
  \tilde p^3n_k\propto
  \begin{cases}
    \tilde p^{3/2}, & \text{decay},\\
    \tilde p^{-3/2}, & \text{annihilation}.
  \end{cases}
  \label{eq:ex-tail-slopes}
\end{equation}
The comoving number from a decay therefore grows like $t$ until the condensate decays, while that from an annihilation converges.

\begin{figure}[ht!]
  \centering
\includegraphics[width=.99\linewidth]{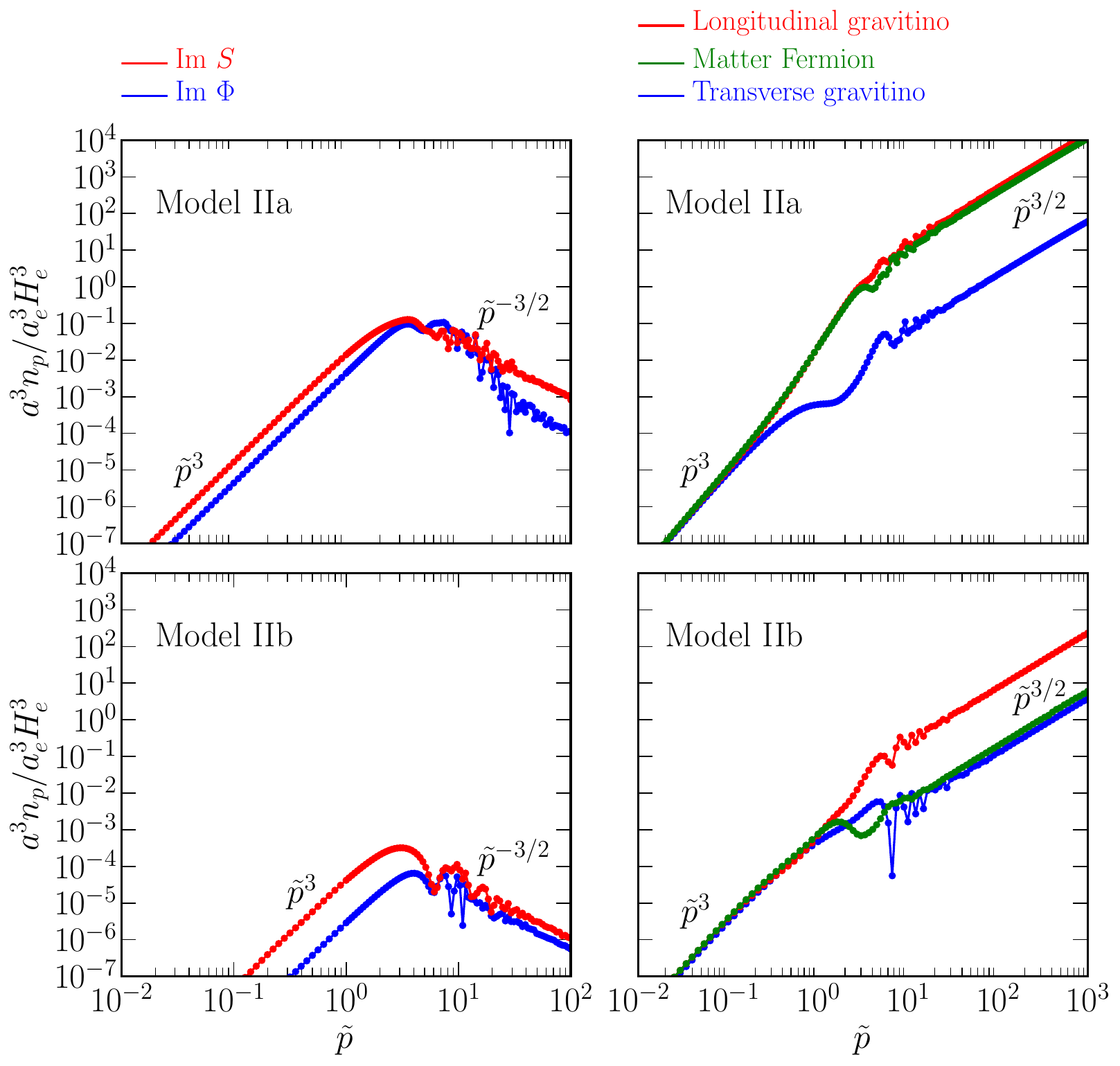}
  \caption{Spectra $a^3n_p/a_e^3H_e^3$ integrating out to $a/a_{\rm e}=3000$ for Model~IIa (top) and Model~IIb (bottom).  The scaling with $\tilde p$ is indicated in the low-$\tilde p$ and high-$\tilde p$ regions.  }  
  \label{fig:model_II-spectra}
\end{figure}

We evolve each mode from the Bunch--Davies initial conditions to $a/a_{\rm e}=3000$, 
with the imaginary scalar block of Sec.~\ref{sec:scalars}. Figure~\ref{fig:model_II-spectra} shows the results. For $\tilde p\lesssim1$, $|\beta_k|$ approaches a constant ($n_p\propto p^3$), which is about $0.2$ for $\chi$ and the fermions in Model IIa, and $10^{-3}$ for $\chi$ and $0.1$ for the fermions in the heavier Model IIb. The first oscillations leave a feature at $\tilde p\simeq3$--$5$, near $m_{\Ree\Phi}/H_{\rm e}\simeq2.5$.

Above it the scalar spectra fall close to the annihilation slope, since no decay into imaginary pairs is open, and are converged at $a/a_{\rm e}=3000$. The fermion spectra rise with the decay slope. In Model~IIa the decay $\phi\to\psi_\ell\tilde\xi$ makes the longitudinal and uneaten spectra nearly coincide, and stabilizer decays give the transverse tail. In Model~IIb the tail comes from the stabilizer and is dominated by the longitudinal gravitino, as for moduli decaying into gravitinos~\cite{Endo:2006zj,Nakamura:2006uc}. All plotted momenta lie below the lowest decay edge, $\tilde p_{\rm edge}=3340$ and $9800$.

This growth is not the catastrophic production of slow gravitinos~\cite{Kolb:2021xfn,Kolb:2021nob}. The two differ in origin, not only in slope. A decay fills momenta only up to the edge, which keeps moving outward as $a$ until the condensate decays, at $H\simeq\Gamma$, and then freezes at $\tilde p_{\rm edge}\simeq(\He/\Gamma)^{2/3}p_*/\He$, as in \Cref{eq:model_I_yield}. The number is therefore finite and set by the branching ratio into gravitinos. A zero of $c_s$ instead produces every mode above some momentum at once, so that spectrum has no edge, and reheating cannot cut it off. Since $c_s$ stays bounded away from zero here, the tails are entirely the perturbative decays of the inflaton and stabilizer condensates~\cite{Endo:2006zj,Nakamura:2006uc,Kawasaki:2006gs}. For gravitational-strength rates the final edge lies far above the computed range.

The comoving numbers follow from \Cref{eq:cgpp-number}. The scalar numbers, and the part of the fermion spectra made at the end of inflation, $\tilde p\lesssim10$, are fixed by $a/a_{\rm e}\simeq50$. The fermion numbers are dominated by the decay tails up to the final edge, so the gravitino abundance depends on the condensate decay rates and the reheating history, as in \Cref{eq:model_I_yield}, rather than on the finite-time spectra shown here.

\subsection{Model III: inflation with supersymmetry breaking along the inflationary direction}
\label{sec:example2}
In Models~I and~II the superpotential does not depend on the inflaton, which has an F-term only through the displacement of $s$ in Model~II. Following Refs.~\cite{Dudas:2016eej, Dudas:2021njv}, we now consider a model in which the inflaton potential arises from the superpotential,
\begin{equation}
  K=-\frac12\left(\Phi-\bar\Phi\right)^2+|S|^2-\frac{|S|^4}{\Lambda^2},
  \qquad
  W=f(\Phi)\left(1+\delta\,\frac{S}{\MP}\right),
  \qquad
  f(\Phi)=\MP^2f_0+\frac{\mu}{2}\,\Phi^2,
  \label{eq:ex2-KW}
\end{equation}
with real positive parameters. The stabilizer $S$ is strongly stabilized for $\Lambda\ll\MP$~\cite{Dudas:2012wi}, and $\delta$ is tuned so that the vacuum at $\Phi=0$ is Minkowski, with $\delta=\sqrt3+\Lambda^2/(2\sqrt3\,\MP^2)+O(\Lambda^4/\MP^4)$. On the real slice, $\Phi=\phi/\sqrt2$ and $S=s/\sqrt2$, the potential and gravitino mass are~\cite{Dudas:2021njv}
\begin{equation}
  V^{(0)}=|f'|^2=\tfrac12\mu^2\phi^2,
  \qquad
  m_{3/2}^{(0)}=\frac{|f|}{\MP^2}=f_0+\frac{\mu\phi^2}{4\MP^2},
  \label{eq:ex2-V0}
\end{equation}
up to $O(\Lambda^2/MP^2)$ corrections. The gravitino mass now follows the inflaton. In the vacuum $\mgrav\simeq f_0$ and supersymmetry is broken by $f_0$, while a displaced inflaton also breaks it through its F-term, $F^\phi=\mu\phi/\sqrt2$. For $\Lambda=0.1\,\MP$ the vacuum conditions give $\delta=1.73493$ and $\langle s\rangle=0.00405\,\MP$, independently of $f_0$. The model retains the same symmetry $\Phi\to-\Phi$ as \Cref{eq:model_I_KW_P}.

As in Models I and II, the goldstino in the vacuum is the $S$ fermion and the uneaten fermion $\tilde\xi$ is the $\Phi$ fermion. The $\Phi$ multiplet now has the mass pattern of a chiral multiplet in a supersymmetry-breaking vacuum,
\begin{equation}
  m_{\tilde\xi}=\frac{\mgrav}{f_0}\left(\mu-f_0\right),
  \qquad
  m_{\Ree\Phi,\,\IIm\Phi}=\big|\mgrav\pm m_{\tilde\xi}\big|,
  \label{eq:ex2-masses}
\end{equation}
and the stabilizer field has $m_S^2\simeq12\mgrav^2 \MP^2 /\Lambda^2$. We take $\Lambda=0.1 \MP$ and the two values of $f_0$ in Table \ref{tab:ex2-cases}. In Model IIIa, $f_0=\mu/\sqrt3$, the imaginary partner of the inflaton is light in the vacuum. In Model IIIb, $f_0=2\mu/\sqrt3$, so $m_{\tilde\xi}<0$ and $\IIm\Phi$ is heavier than the inflaton. Starting on the valley at $\phi_i=6.50 \MP$, each case has $10.8$ $e$-folds of inflation.

\begin{table}[h!]
  \centering
  \small
  \setlength{\tabcolsep}{5pt}
  \begin{tabular}{cccccccccc}
    \toprule
    & $f_0/\mu$ & $\mgrav$ & $m_{\tilde\xi}$ & $m_{\Ree\Phi}$ & $m_{\IIm\Phi}$
    & $m_{\Ree S}$ & $m_{\IIm S}$ & $H_{\rm e}$ & $c_{s,\min}$ $(a/a_{\rm e})$\\
    \midrule
    Model IIIa & $1/\sqrt3$ & $0.5802$ & $0.4247$  & $1.005$ & $0.1555$ & $20.30$ & $20.13$ & $0.507$ & $0.75$ $(1.51)$\\
    Model IIIb & $2/\sqrt3$ & $1.160$  & $-0.1555$ & $1.005$ & $1.316$  & $40.60$ & $40.26$ & $0.507$ & $0.92$ $(1.35)$\\
    \bottomrule
  \end{tabular}
  \caption{The two cases of \Cref{eq:ex2-KW} with $\Lambda=0.1 \MP$. Masses and $H_{\rm e}$
  are in units of $\mu$ and satisfy \Cref{eq:ex2-masses}. The last column gives the smallest sound speed after inflation.}
  \label{tab:ex2-cases}
\end{table}

\begin{figure}[t]
  \centering
  \includegraphics[width=0.96\linewidth]{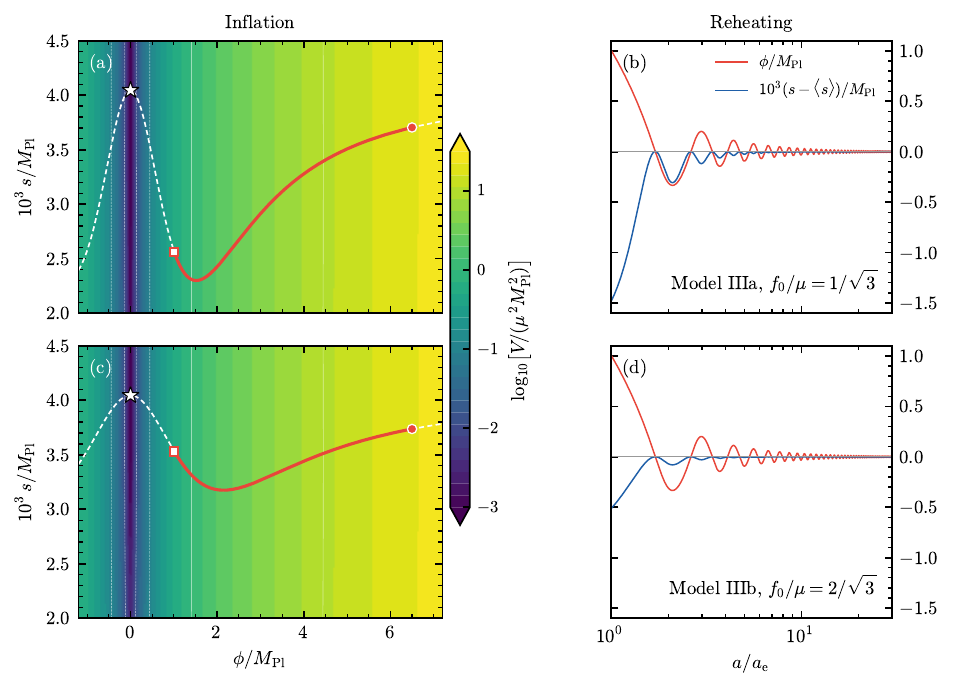}
  \caption{Background for Model~IIIa (top) and Model~IIIb (bottom), with $\phi$ and $s$ in units of $\MP$ and the potential in units of $\mu^2\MP^2$. (a, c) The inflationary trajectory (red) on the real slice, from $\phi_i$ (circle) to the end of inflation (square), on the $\phi$-dependent minimum of $s$ (white dashed); the white star marks the vacuum. (b, d) $\phi$ and $10^3(s-\langle s\rangle)$ during the first oscillations. The stabilizer follows $\langle s\rangle_\phi$, so $s$ oscillates at twice the inflaton frequency and stays below $\langle s\rangle$.}
  \label{fig:ex2-fields}
\end{figure}

During inflation $s$ follows its $\phi$-dependent minimum~\cite{Dudas:2021njv} \, ,
\begin{equation}
  \langle s\rangle_\phi=\frac{2m_{3/2}^{(0)2}-V^{(0)}/\MP^2}{m_{3/2}^{(0)2}}\,
  \frac{\Lambda^2}{2\sqrt6\,\MP}+O\!\left(\frac{\Lambda^4}{\MP^3}\right),
  \label{eq:ex2-valley}
\end{equation}
which gives $s=0.0026\MP$ (Model IIIa) and $0.0035\MP$ (Model IIIb) at the end of inflation, at $\phi_{\rm e}=1.01\MP$, and approaches $\langle s\rangle$ $=0.00405\MP$ at $\phi=0$. As in Model~I, and unlike Model~II, the stabilizer is twenty and forty times heavier than the inflaton and follows this minimum adiabatically also during the oscillations. It therefore oscillates with $\phi^2$, at twice the inflaton frequency, and stays below $\langle s\rangle$ (Fig.~\ref{fig:ex2-fields}). Its free oscillation about the minimum is below $10^{-9}$ of the inflaton amplitude, so $S$ forms no separate condensate.

\begin{figure}[ht]
  \centering
  \includegraphics[width=\linewidth]{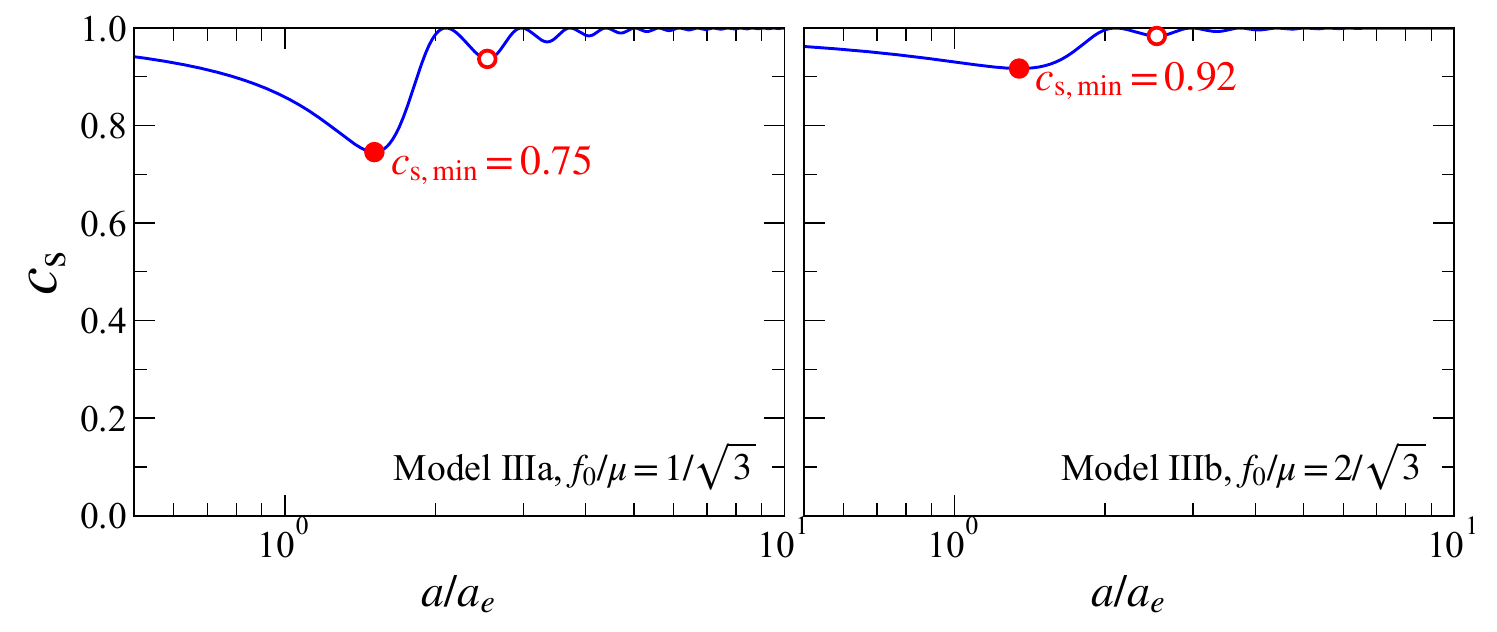}
  \caption{The sound speed $c_s$ for Models~IIIa and~IIIb. Filled and open red dots mark the deepest and second-deepest minima after inflation. 
  }
  \label{fig:ex2-cs}
\end{figure}

The inflaton now breaks supersymmetry through both its F-term and its kinetic energy, which oscillate in quadrature. With $|F|^2-|F^\phi|^2\simeq3 \MP^2 m_{3/2}^{(0)2}$ along $S$, \Cref{eq:sh-wedge,eq:sh-longitudinal-sound-speed} give~\cite{Dudas:2021njv}
\begin{equation}
  c_s^2=1-\frac{6\MP^2\dot\phi^2m_{3/2}^{(0)2}}
{\left(\tfrac12\dot\phi^2+V^{(0)}+3\MP^2m_{3/2}^{(0)2}\right)^2} +O\!\left(\frac{\Lambda^2}{\MP^2}\right).
  \label{eq:ex2-cs}
\end{equation}
At $\phi=0$ this becomes $c_s=|\tfrac12\dot\phi^2-3\MP^2\mgrav^2|/(\tfrac12\dot\phi^2+3\MP^2\mgrav^2)$, the form of \Cref{eq:ex-cs} with $M^2\to3\mgrav^2$. Since the kinetic energy at a zero crossing is $\simeq3 \MP^2 H^2$, $c_s$ can approach zero only near $H\simeq\mgrav$, that is, at $a/a_{\rm e}\simeq(H_{\rm e}/f_0)^{2/3}$. In both cases $H$ falls below $\mgrav$ before inflation ends, at $a/a_{\rm e}=0.92$ and $0.58$, so at the zero crossings $c_s$ can no longer vanish, and the minima are shallow: $c_{s,\min}=0.75$ at $a/a_{\rm e}=1.51$ and $0.92$ at $1.35$ (\Cref{fig:ex2-cs}).\footnote{For $f_0\ll\mu$ the condition $H\simeq\mgrav$ is met during the oscillations and $c_s$ dips. For $f_0=0.1\,\mu/\sqrt3$ we find $c_{s,\min}=0.12$ at $a/a_{\rm e}=3.4$.}

Since $S$ does not oscillate freely, only the inflaton produces particles after inflation, through the channels of Models I and II. In Model IIIa the decay $\phi\to\psi_\ell\tilde\xi$ sits exactly at threshold, $m_{\Ree\Phi}=\mgrav+m_{\tilde\xi}$ by \Cref{eq:ex2-masses}, and has no phase space, while annihilation produces gravitino pairs, $\tilde\xi\tilde\xi$ and $\chi\chi$. In Model~IIIb the decay is closed, as is annihilation into gravitino pairs and $\chi\chi$, leaving only $\tilde\xi\tilde\xi$. The imaginary stabilizer component $\sigma$ is too heavy for any channel. All open channels are therefore annihilations, with tails $\tilde p^3n_k\propto\tilde p^{-3/2}$ (\Cref{eq:ex-tail-slopes}) below edges at $p_*/H_{\rm e}=1.6$--$2.0$ (\Cref{eq:ex-edges}).

\begin{figure}[t]
  \centering
  \includegraphics[width=.95\linewidth]{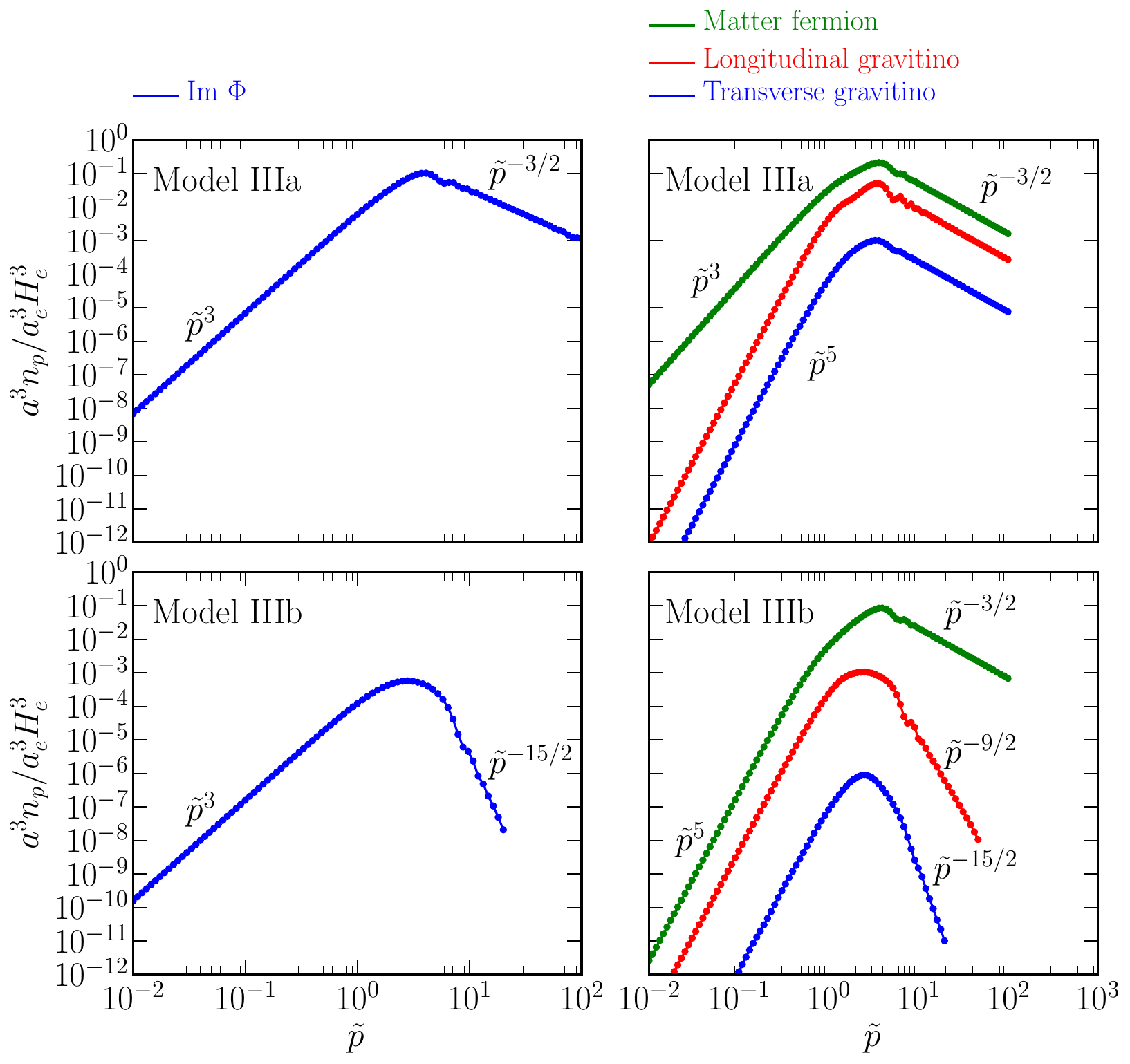}
  \caption{Spectra $a^3n_p/a_{\rm e}^3\He^3$ evaluated at $a/a_{\rm e}=2000$ for Model~IIIa (top) and Model~IIIb (bottom). The scaling with $\tilde p$ is indicated in the low-$\tilde p$ and high-$\tilde p$ regions. The imaginary stabilizer component $\sigma={\rm Im}\,S$ is much heavier than $H$, and its production is exponentially suppressed.}
  \label{fig:modelIII-spectra}
\end{figure}

We evolve each momentum to $a/a_{\rm e}=2000$. Fig.~\ref{fig:modelIII-spectra} shows the imaginary scalar components and the fermions. All plotted momenta lie below the edges, at $\tilde p\gtrsim3200$. The imaginary components are heavy during inflation, and their $n_k$ approaches a constant for $\tilde p\lesssim1$: $n_k\simeq0.13$ for $\chi$ in Model IIIa, where it is light in the vacuum, and $3\times10^{-3}$ in Model IIIb. The fermions behave differently. As $k\to0$ their mode equations reduce to the mass terms, whose eigenvectors do not rotate as long as the masses keep their sign. Production then starts at order $(k/am)^2$, and the gravitino occupations scale as $n_k\propto\tilde p^2$. The uneaten fermion is the exception in Model IIIa. Its mass is negative during inflation, where $m_{3/2}^{(0)}>\mu$, and positive in the vacuum, where $f_0<\mu$. It changes sign where $m_{3/2}^{(0)}=\mu$, at $\phi\simeq1.3\,\MP$, shortly before the end of inflation, and long-wavelength modes cannot follow: they end up in the negative-frequency state, so $n_k\to1$, the Pauli limit. In Model IIIb, $f_0>\mu$, the mass keeps its sign, and the uneaten fermion also has $n_k\propto\tilde p^2$.

The spectra peak at $\tilde p\simeq3$--$4$, close to $m_{\Ree\Phi}/H_{\rm e}\simeq2$, and fall above it. In Model IIIa all species follow the annihilation slope, fed by $\phi\phi\to\chi\chi$, $\psi\psi$ and $\tilde\xi\tilde\xi$. In Model IIIb only the uneaten fermion does. The gravitinos and $\chi$, with no open channel, fall steeply and reach the numerical floor, $n_k\lesssim10^{-12}$, at $\tilde p\gtrsim30$. In both cases $\sigma$ stays far below the other species. In Model IIIa the helicity-$\frac12$ occupations at $\tilde p\gtrsim30$ still change slowly, because of the decay at
threshold; below $\tilde p\simeq20$ they are converged.

Since all open channels are annihilations, the comoving numbers, \Cref{eq:cgpp-number}, converge, and they are fixed by the end of inflation and the first oscillations, $\tilde p\lesssim10$. In Model IIIa, for example, the comoving $\chi$ number is $a^3n/(a_{\rm e}H_{\rm e})^3=0.140$, unchanged to $0.2\%$ between $a/a_{\rm e}=50$ and $600$, with $3\%$ from $\tilde p>30$.

Model~III thus differs from Models~I and~II in how the inflaton breaks supersymmetry and in how the stabilizer behaves. In Model~I the inflaton has no F-term, and $c_s$ can vanish during the first oscillations. Here its F-term follows $\phi$, and $c_s$ can dip only near $H\simeq\mgrav$, which is reached before inflation ends. In Model~II the stabilizer responds to the inflaton, oscillates freely and decays into gravitinos, so the gravitino number grows in time. Here it is strongly stabilized and follows its minimum, and the gravitino number converges after the first oscillations.

\section{Conclusion}
\label{sec:conclusion}

In this paper, we studied the phenomenon of cosmological gravitational particle production in $\cN=1$ supergravity with $N$ chiral multiplets and a general K\"ahler metric. For three example models, we employed numerical methods to calculate the spectra of various spectator fields. We focus in particular on the spin-$\frac32$ gravitino, since earlier work had identified the possibility of an instability in its longitudinal polarization modes (helicity $\pm1/2$) if its sound speed vanishes after inflation, $c_s=0$, leading to ``catastrophic'' production.  Here we find that mixing between the longitudinal gravitino and the $N-1$ uneaten matter fermions plays an important role in avoiding the catastrophic production.

In unitary gauge, the longitudinal gravitino and the $N-1$ uneaten fermions form one coupled system, and we parametrize their mixing with $\Delta$. For any number of chiral multiplets and any K\"ahler metric, the gradient matrix of the coupled system is unitary. Consequently, the gravitino's high-momentum modes propagate at the speed of light, even if the sound speed vanishes. Moreover, the sound speed and the mixing are related by $c_s^2+\Delta^2=1$, so a small sound speed signals strong mixing rather than slow propagation. Catastrophic production requires a vanishing $c_s$ and a longitudinal gravitino with no matter fermion to mix with, as when an orthogonal constraint removes the inflatino. By contrast, in Model~I $c_s$ vanishes twice during the first inflaton oscillation, yet the mixing prevents catastrophic production (Fig.~3).

In unitary gauge, the longitudinal gravitino and the $N-1$ uneaten fermions form one coupled system, and we parametrize their mixing with $\Delta$.  For any number of chiral multiplets and any K\"ahler metric, the gradient matrix of the coupled system is unitary. Consequently, the gravitino's high-momentum modes propagate at the speed of light, even if the sound speed vanishes.  Moreover, the sound speed $c_s$ and mixing $\Delta$ are related by $c_s^2 + \Delta^2 = 1$, which reveals that small sound speed signals strong mixing, rather than slow propagation.  Catastrophic production occurs only for models in which there is no mixing, i.e. $\Delta = 0$, and in which $c_s = 0$ momentarily after inflation. By contrast Model~I has $c_s=0$ twice during the first inflaton oscillation, yet there is no catastrophic particle production due to the mixing (\Cref{fig:model_I-spectra}).

One of the key points of this work is that the mixing prevents the catastrophe, but it does not make gravitino production small. Some spectra rise toward high momentum as a result of the inflaton's perturbative decays. The inflaton decays into a longitudinal gravitino and a matter fermion when this channel is open, and a stabilizer field left oscillating after inflation also decays into gravitinos. Each decay fills the gravitino's spectrum up to a threshold $p \sim am$ that keeps moving outward until the condensate has fully decayed, so the yield scales as $1/\Gamma\propto T_{\rm RH}^{-2}$ (\Cref{eq:model_I_yield}) and the final abundance depends on the reheating history rather than only on the inflationary model.

Whether $c_s$ actually becomes small depends on how the inflaton breaks supersymmetry. For an inflaton without an F-term, $c_s$ vanishes whenever $H\geq\mgrav$ at a zero crossing. A weakly stabilized supersymmetry-breaking field interacts with the inflaton and, in Model~II, lifts the minima to $0.33$ and $0.73$, while an inflaton F-term confines the dips to $H\simeq\mgrav$, which in Model~III is already reached before the end of inflation. In all our examples the transverse gravitino is subdominant, and the dominant production comes from the longitudinal gravitino and the matter fermion. The imaginary scalars get Hubble-scale masses during inflation and are produced in smaller numbers, unless a scalar is light in the vacuum.

The framework can be readily extended beyond the cases studied here. We assumed real field trajectories and no vector multiplets. Complex trajectories couple the real and imaginary scalar blocks and add a composite K\"ahler connection to the fermion equations, while D-term breaking adds gauginos to the mixing. Quadratic inflation was chosen for its simple background, and the same calculation applies to models consistent with current CMB data, such as $\alpha$-attractors.

The sound speed can vanish only for gravitinos lighter than the Hubble rate at the end of inflation, with $m_{3/2} \lesssim H_{\rm e}$. In constrained models, the catastrophic production that follows would have put such light gravitinos in serious trouble, but once the matter fermions are included the catastrophic production does not occur. The usual gravitino problem is still there. The inflaton and stabilizer keep decaying into gravitinos until they are gone, so the yield grows as $\TRH^{-2}$, and it is larger for lighter gravitinos. This comes on top of the thermal production that already constrains light and TeV scale gravitinos. Our benchmarks have $\mgrav\sim10^{12}$--$10^{13}\,$GeV, but whether $c_s$ becomes small depends only on $\mgrav/H$.

Two extensions are needed before these spectra can be turned into gravitino abundances. A radiation bath enters our equations only through $H$, and a fluid that is not part of the supergravity background breaks the sum rule. The fermions of a supersymmetric plasma should provide the missing mixing, although a proper treatment of the thermal state of the bath is needed to confirm this. The decay tails also extend far beyond the momenta we compute, and following them to late times calls for a Boltzmann treatment matched to our spectra. We do not expect either to change the main conclusion, namely that with matter fermions present a vanishing sound speed does not by itself lead to catastrophic gravitino production.

Finally, our models contain no Standard Model fields. Within them the gravitino is stable. If the Standard Model particles are included, the gravitino can decay into particles and their superpartners, and its lifetime then decides whether the yields found here are constrained by BBN or contribute to the dark matter.

\acknowledgments
We thank Marcos A. G. Garc\'ia for useful discussions. The work of E.W.K., S.V., and J.W. was supported by the Kavli Institute for Cosmological Physics at the University of Chicago. This material is based upon work supported (in part: A.J.L.) by the National Science Foundation under Grant No.~PHY-2412797. E.M. is supported in part by a Discovery Grant from the Natural Sciences and Engineering Research Council of Canada.

\newpage
\appendix

\section{Fermion sector}
\label{app:reduction}
This appendix derives the fermion equations of \Cref{sec:lagrangian} from the quadratic action of $\cN=1$ supergravity~\cite{Freedman:1976xh,Deser:1976eh} with $N$ chiral multiplets~\cite{Cremmer:1978hn, Cremmer:1982wb,Cremmer:1982en, Bagger:1982ab,Wess:1992cp,Freedman:2012zz}. Four-fermion terms do not contribute to the linearized equations on a bosonic background.

\subsection{Conventions}
\label{app:notation}
The vierbein (tetrad) obeys $g_{\mu\nu}=e_\mu{}^ae_\nu{}^b\eta_{ab}$ with $\eta_{ab}=\diag(1,-1,-1,-1)$ and $e\equiv\det(e_\mu{}^a)=\sqrt{-g}$. The spacetime Christoffel symbols are $\Gamma^\rho{}_{\mu\nu}=\frac12g^{\rho\sigma}(\partial_\mu g_{\nu\sigma}+\partial_\nu g_{\mu\sigma}-\partial_\sigma g_{\mu\nu})$, with Greek indices, and are distinct from the K\"ahler connection $\Gamma^I{}_{JK}$ of \Cref{sec:lagrangian}. The Riemann tensor is
\begin{equation*}
  R^\rho{}_{\sigma\mu\nu}=\partial_\mu\Gamma^\rho{}_{\nu\sigma}-\partial_\nu\Gamma^\rho{}_{\mu\sigma}
  +\Gamma^\rho{}_{\mu\lambda}\Gamma^\lambda{}_{\nu\sigma}-\Gamma^\rho{}_{\nu\lambda}\Gamma^\lambda{}_{\mu\sigma},
\end{equation*}
with $R_{\mu\nu}=R^\rho{}_{\mu\rho\nu}$, so that $R=-6a''/a^3$ on a spatially flat FLRW background. The Dirac matrices obey $\{\gamma^a,\gamma^b\}=2\eta^{ab}$, $\gamma^{ab}$ and $\gamma^{abc}$ are antisymmetrized products with unit weight, $\gamma_5=\ii\gamma^0\gamma^1\gamma^2\gamma^3$, $P_{L,R}=\frac12(1\mp\gamma_5)$, $\bar\psi=\psi^\dagger\gamma^0$ and $\psi^c=C\bar\psi^T$ with $C\gamma^{aT}C^{-1}=-\gamma^a$. A left-handed Weyl spinor is embedded as a four-component $\chi_L$ with $P_L\chi_L=\chi_L$, and
\begin{equation}
  \chi_R\equiv(\chi_L)^c,
  \qquad
  \chi\equiv\chi_L+\chi_R=\chi^c
  \label{eq:app-weyl-majorana}
\end{equation}
is the corresponding Majorana spinor. The spinor covariant derivative is
\begin{equation}
\nabla_\mu\psi=\partial_\mu\psi+\frac14\,\omega_\mu{}^{ab}\gamma_{ab}\psi,
  \qquad
  \omega_\mu{}^{ab}=e_\nu{}^a\left(\partial_\mu e^{\nu b}+\Gamma^\nu{}_{\mu\lambda}e^{\lambda b}\right).
  \label{eq:app-spin-connection}
\end{equation}
On the FLRW background $e_\mu{}^a=a\,\delta_\mu^a$, and a spin-$\frac12$ field rescaled as
$\lambda=a^{3/2}\psi$ has
\begin{equation}
e\,\bar\psi\,\ii\gamma^\mu\nabla_\mu\psi=\bar\lambda\,\ii\gamma^a\partial_a\lambda+\text{total derivative},
  \label{eq:app-conformal-rescaling}
\end{equation}
without spin connection. Spatial Fourier modes are $f(\eta,\bm x)=\int\dd^3k\,(2\pi)^{-3}e^{\ii\bm k\cdot\bm x}f_{\bm k}(\eta)$, and boldface products are Euclidean sums over flat spatial indices, with $(\bm\gamma\cdot\bm k)^2=-k^2$ and $\bm\gamma\cdot\bm\gamma=-3$.

\subsection{Fermionic Lagrangian}
\label{subsec:fermionic-lagrangian}
Before gauge fixing, the fermionic Lagrangian is~\cite{Cremmer:1982en,Wess:1992cp,Freedman:2012zz}
\begin{align}
  e^{-1}\mathcal L_F
  ={}&
  -\frac{\ii}{4}\bar\psi_\mu\gamma^{\mu\nu\rho}\overleftrightarrow{\cD}_\nu\psi_\rho
  -\frac12\,\bar\psi_\mu\left(mP_R+\bar mP_L\right)\gamma^{\mu\nu}\psi_\nu
  \nonumber\\
  &+\ii K_{I\bar J}\,\bar\chi^{\bar J}\bar\sigma^\mu\cD_\mu\chi^I
  -\frac12\left(M^{(\chi)}_{IJ}\chi^I\chi^J+\text{h.c.}\right)
  \nonumber\\
  &+\frac{\sqrt2}{\MP}\,K_{I\bar J}\,\bar\psi_\mu\gamma^{\nu\mu}
  \left(\chi_L^I\partial_\nu\bar\Phi^{\bar J}+\chi_R^{\bar J}\partial_\nu\Phi^I\right)
  +\frac{\ii}{\sqrt2\,\MP}\,\bar\psi_\mu\gamma^\mu\upsilon,
  \label{eq:fermionic-lagrangian}
\end{align}
with $m$ and $M^{(\chi)}_{IJ}$ of \Cref{sec:lagrangian}. Its form on cosmological backgrounds was developed in Refs.~\cite{Kallosh:1999jj,Giudice:1999yt,Kallosh:2000ve,Nilles:2001ry,Nilles:2001fg,Ema:2016oxl}. The second line is written in two-component notation for the Weyl spinors $\chi^I$. The third line and the rest of this appendix use their four-component embeddings $\chi_L^I$ and $\chi_R^{\bar I}=(\chi_L^I)^c$ of \Cref{eq:app-weyl-majorana}, and the goldstino is
\begin{equation}
  \upsilon=\upsilon_L+(\upsilon_L)^c,
  \qquad
  \upsilon_L=-K_{I\bar J}\left(\bar F^{\bar J}\chi_L^I+\ii\,\slashed{\partial}\Phi^I\chi_R^{\bar J}\right),
  \label{eq:goldstino-left}
\end{equation}
which contains both the F-terms and the scalar velocities. Unitary gauge removes the last term of \Cref{eq:fermionic-lagrangian}. The covariant derivatives are
\begin{equation}
  \cD_\mu\psi_\nu=\left(\nabla_\mu+\ii\mathscr A_\mu\gamma_5\right)\psi_\nu-\Gamma^\rho{}_{\mu\nu}\psi_\rho,
  \qquad
\cD_\mu\chi^I=\nabla_\mu\chi^I+\Gamma^I{}_{JK}\,\partial_\mu\Phi^J\chi^K+\ii\mathscr A_\mu\chi^I,
  \label{eq:covariant-derivatives}
\end{equation}
with the composite K\"ahler connection $\mathscr A_\mu=\ii(K_I\partial_\mu\Phi^I-K_{\bar I}\partial_\mu\bar\Phi^{\bar I})/(4\MP^2)$. The Christoffel term of $\cD_\mu\psi_\nu$ drops out by the antisymmetry of $\gamma^{\mu\nu\rho}$. The sign of the gravitino kinetic term is fixed by positivity of the helicity-$\pm\frac32$ modes. Under a K\"ahler transformation
\begin{equation}
  K\rightarrow K+\Omega+\bar\Omega,
  \qquad
  W\rightarrow e^{-\Omega/\MP^2}W,
  \qquad
  \psi_\mu\rightarrow e^{\ii\vartheta\gamma_5/2}\psi_\mu,
  \qquad
  \chi_L^I\rightarrow e^{\ii\vartheta/2}\chi_L^I,
  \label{eq:kahler-transformation}
\end{equation}
with $\vartheta=\IIm\Omega/\MP^2$, $m\rightarrow e^{-\ii\vartheta}m$ and $\mathscr A_\mu\rightarrow\mathscr A_\mu-\frac12\partial_\mu\vartheta$, the Lagrangian is invariant, and $\mgrav$, $|F|^2$ and $V$ do not change.

\subsection{Unitary gauge and the physical fermions}
\label{subsec:superhiggs-reduction-app}
We use the breaking parameters of \Cref{eq:sh-rhoSB,eq:sh-pSB,eq:sh-pm,eq:sh-wedge} and $\rho_{\rm SB}=3\MP^2(H^2+\mgrav^2)$, and impose unitary gauge, $\upsilon=0$, where $\rho_{\rm SB}>0$. On the real trajectories of \Cref{subsec:superhiggs-reduction}, $m=\bar m$, $\mathscr A_\mu=0$ and $\cD_tm=\dot m$, while the K\"ahler metric can be curved.

\paragraph{Gravitino.}
Varying \Cref{eq:fermionic-lagrangian} with respect to $\bar\psi_\mu$ in unitary gauge gives
\begin{equation}
  -\ii\gamma^{\mu\nu\rho}\nabla_\nu\psi_\rho-m\,\gamma^{\mu\nu}\psi_\nu
  +\frac{\sqrt2}{\MP}\,K_{I\bar J}\gamma^{\nu\mu}
  \left(\chi_L^I\partial_\nu\bar\Phi^{\bar J}+\chi_R^{\bar J}\partial_\nu\Phi^I\right)=0.
  \label{eq:sh-gravitino-eom}
\end{equation}
On a homogeneous background $\partial_\nu\Phi^I\propto\delta_\nu^0$, and $\gamma^{0\nu\rho}$ and $\gamma^{0\nu}$ vanish when $\nu$ or $\rho$ is $0$. The component $\psi_0$ is then a Lagrange multiplier, and its equation constrains the spatial components. From here on $\gamma^0$ and $\gamma^i$ are flat-frame matrices and $\partial_i\to\ii k_i$. With $\psi^\ell\equiv\bm\gamma\cdot\bm\psi$ and $\bm k\cdot\bm\psi^t=\bm\gamma\cdot\bm\psi^t=0$,
\begin{align}
  \bm\psi
  &=\bm\psi^t
  +\left[-\frac12\,\bm\gamma+\frac{\bm k}{2k^2}\left(\bm k\cdot\bm\gamma\right)\right]\psi^\ell
  +\left[\frac{3\bm k}{2k^2}+\frac{\bm\gamma}{2k^2}\left(\bm k\cdot\bm\gamma\right)\right]\bm k\cdot\bm\psi,
  \nonumber\\
  \bm k\cdot\bm\psi&=\left[a\,m-\bm\gamma\cdot\bm k+\ii aH\gamma^0\right]\psi^\ell,
  \label{eq:sh-gravitino-decomposition}
\end{align}
where the second relation is the constraint in conformal time. The transverse modes decouple from $\psi^\ell$ and from the matter fermions, because $\bar\psi_i^t\gamma^{0i}=0$. With
$\Psi_i^t=a^{1/2}\psi_i^t$,
\begin{equation}
  \mathcal L_t
  =\frac12\,\bar\Psi_i^t\left(\ii\gamma^0\partial_\eta-\bm\gamma\cdot\bm k-a\,m\right)\Psi_i^t.
  \label{eq:sh-transverse-lagrangian}
\end{equation}
For $\bm k$ along $z$, a mode of helicity $h=\frac32s$ has a spinor factor with $\sigma^3$ eigenvalue $s$ in both chiral blocks, and $u_A\equiv(u_L+u_R)/\sqrt2$ and $u_B\equiv s\,(u_R-u_L)/\sqrt2$ of its chiral components obey \Cref{eq:sh-transverse-modes}.

Inserting \Cref{eq:sh-gravitino-decomposition} into the action and using $\rho_{\rm SB}=3\MP^2(H^2+\mgrav^2)$ gives the longitudinal kinetic term $\frac{\ii}{2}\,a^3\rho_{\rm SB}(2\MP^2k^2)^{-1}\psi^{\ell\dagger}\partial_\eta\psi^\ell$, positive for $\rho_{\rm SB}>0$. The canonical field is
\begin{equation}
  \Psi^\ell\equiv-\frac{a^{3/2}\sqrt{\rho_{\rm SB}}}{\sqrt2\,k^2\MP}\,\ii\left(\bm\gamma\cdot\bm k\right)\psi^\ell,
  \label{eq:sh-longitudinal-canonical}
\end{equation}
and its diagonal block is
\begin{equation}
  \mathcal L_{\ell}
  =\frac12\,\bar\Psi^\ell
  \left[\ii\gamma^0\partial_\eta+\left(A_1+\ii A_2\gamma^0\right)\bm\gamma\cdot\bm k-a\,m_\ell\right]
  \Psi^\ell,
  \label{eq:sh-longitudinal-block}
\end{equation}
with the coefficients of \Cref{eq:sh-longitudinal-coefficients}. With $u_A$ and $u_B$ defined as above, this block gives \Cref{eq:sh-longitudinal-modes}. The rotation $\Psi^\ell\rightarrow e^{\ii\beta\gamma^0}\Psi^\ell$ shifts $a\,m_\ell$ by $\beta'$ and multiplies $A_1+\ii A_2$ by $e^{-2\ii\beta}$. The $N=1$ literature~\cite{Kallosh:1999jj,Giudice:1999yt,Kallosh:2000ve} uses it to set the diagonal mass to $m$. For $N>1$ it also rotates the mixing with matter, so we do not use it.

\paragraph{Matter fermions.}
With \Cref{eq:sh-chiralino-rescaling,eq:sh-frame-connection} and \Cref{eq:app-conformal-rescaling}, the chiral terms of \Cref{eq:fermionic-lagrangian} become \Cref{eq:rescaled-chiralino-lagrangian}, where the single power of $a$ in the mass term is $a^4(a^{-3/2})^2$. With $\slashed\partial\Phi^I=\gamma^0\dot\Phi^I$ and the polar form \Cref{eq:sh-breaking-angles}, the goldstino \Cref{eq:goldstino-left} becomes
\begin{equation}
  \upsilon=a^{-3/2}\sum_a\left(f_a-\ii\gamma^0v_a\right)\xi^a
  =a^{-3/2}\sqrt{\rho_{\rm SB}}\,\sum_a\alpha_a\,e^{-\ii\gamma^0\theta_a}\xi^a,
  \label{eq:sh-goldstino-direction}
\end{equation}
since $(\gamma^0)^2=1$. Unitary gauge removes this combination, and its degrees of freedom reappear in $\Psi^\ell$. The remaining fields are  $\xi^a=e^{\ii\gamma^0\theta_a}E_{an}\tilde\xi^n$, for which $\upsilon\propto\sum_a\alpha_aE_{an}\tilde\xi^n=0$. The $\tilde\xi^n$ are canonically normalized Majorana fermions, because $e^{\ii\gamma^0\theta_a}$ is unitary and commutes with charge conjugation, and $E^TE=\1$.

In unitary gauge the mixing in \Cref{eq:fermionic-lagrangian} reduces to its velocity term. On a homogeneous background the transverse modes drop out of it, because $\sum_i\bar\psi_i\gamma^{0i}=-\overline{\psi^\ell}\gamma^0$, and
\begin{equation}
  \mathcal L_{\ell\chi}
  =-\frac{2}{\sqrt{\rho_{\rm SB}}}\,\bar\Psi^\ell\,\ii\left(\bm\gamma\cdot\bm k\right)\gamma^0
  \sum_av_a\,\xi^a.
  \label{eq:sh-longitudinal-mixing}
\end{equation}
The F-terms do not enter, so $\Psi^\ell$ couples through a gradient term to the matter fermion along the scalar velocity.

\subsection{Coupled helicity-\texorpdfstring{$\frac12$}{1/2} system}
\label{subsec:helicity-half-app}
With $\Psi^\ell$ in the first slot, along the goldstino direction $\alpha$, and $X\equiv(\Psi^\ell,\tilde\xi^1,\ldots,\tilde\xi^{N-1})$, \Cref{eq:sh-longitudinal-block,eq:rescaled-chiralino-lagrangian,eq:sh-longitudinal-mixing} combine, up to a total derivative, into
\begin{equation}
  \mathcal L_{1/2}
  =\frac12\,\bar X\left[\ii\gamma^0\partial_\eta
  -\left(\bm\gamma\cdot\bm k\right)O^Te^{2\ii\gamma^0\Theta}O
  -a\,\diag\!\left(m_\ell,\ E^T\left[e^{-\ii\gamma^0\Theta}Me^{\ii\gamma^0\Theta}+\dot\Theta\right]E\right)\right]X,
  \label{eq:half-lagrangian}
\end{equation}
with $\Theta=\diag(\theta_1,\ldots,\theta_N)$, and $O=(\alpha,E)$, with $E$ transported as in \Cref{eq:sh-uneaten-transport}. The longitudinal gravitino mixes with the uneaten fermions only through the gradient term. The rates $\dot\theta_a$ follow from the background equations, which in the parallel frame read
\begin{equation}
  \dot f_a=M_{ab}v_b+m\,v_a,
  \qquad
  \dot v_a=-3Hv_a-M_{ab}f_b+2m\,f_a,
  \label{eq:background-frame-identities}
\end{equation}
so that
\begin{equation}
  \dot\theta_a
  =\frac{f_a\dot v_a-v_a\dot f_a}{r_a^2}
  =\frac{-3Hf_av_a+m\left(2f_a^2-v_a^2\right)-M_{ab}\left(f_af_b+v_av_b\right)}{r_a^2}.
  \label{eq:half-thetadot}
\end{equation}
Every entry of \Cref{eq:half-lagrangian} is then algebraic in $f_a$, $v_a$, $M_{ab}$, $m$ and $H$. On $(u_A,u_B)$, $\gamma^0$ acts as $\sigma_3$ and $\gamma^0\bm\gamma\cdot\hat{\bm k}$ as $\sigma_1$, so $e^{\ii\gamma^0\theta_a}$ becomes $e^{\ii\theta_a}$ on $u_A$ and $e^{-\ii\theta_a}$ on $u_B$. This gives \Cref{eq:half-modes} with the matrices $\mathsf A$ and $\tilde M$ of \Cref{eq:half-AB}, and the unitarity of $\mathsf A$ gives \Cref{eq:sh-mixing-sum-rule}.

\paragraph{Two chiral multiplets.}
For $N=2$ the uneaten fermion in unitary gauge can be taken as the normalized matter fermion along the scalar velocity,
\begin{equation}
  \hat\Upsilon\equiv\frac{2}{\Delta\sqrt{\rho_{\rm SB}}}\sum_av_a\xi^a
  =\frac{2}{\Delta\sqrt{\rho_{\rm SB}}}\,K_{I \bar{J}}\,\dot{\bar{\Phi}}^{\bar{J}}\lambda^I,
  \qquad
  \lambda^I\equiv a^{3/2}\chi^I.
  \label{eq:half-Upsilon}
\end{equation}
It differs from $\tilde\xi^1$ by a time-dependent rotation $e^{\ii\gamma^0\beta}$, whose derivative term shifts the uneaten mass in \Cref{eq:half-lagrangian}. On $X=(\Psi^\ell,\hat\Upsilon)$ the Lagrangian becomes
\begin{equation}
  \mathcal L_{1/2}
  =\frac12\,\bar X\left[\ii\gamma^0\partial_\eta+\mathsf G\,\bm\gamma\cdot\bm k-a\,\mathsf M_2\right]X,
  \qquad
  \mathsf G=A_1+\ii\gamma^0\mathsf N,
  \label{eq:half-matrices}
\end{equation}
with $\mathsf N$ and $\mathsf M_2=\diag(m_\ell,m_\Upsilon)$ of \Cref{eq:half-modes-N2,eq:half-real}, which gives \Cref{eq:half-modes-N2}. With $\gamma^\mu_{\rm NPS}=-\ii\gamma^\mu$, fixed by comparing the transverse equations, \Cref{eq:half-matrices,eq:half-real} coincide with Eqs.~(4.34)--(4.36) of Ref.~\cite{Nilles:2001fg}, whose trace $m_{11}+m_{22}$ is $\sum_{a} M_{aa}$ for a minimal K\"ahler potential. For a general metric the Christoffel symbols enter through $M^{(\chi)}_{IJ}$ and through \Cref{eq:background-frame-identities}.

The covariant two-field equations of Ref.~\cite{Kallosh:2000ve} give the same system. They use the noncanonical variables $\theta=\bm\gamma\cdot\bm\psi$ and $\Upsilon=a\,K_{I \bar{J}}\dot{\bar{\Phi}}^{\bar J}\chi^I$, and contain a matrix $\widehat F$ that couples $\Upsilon$ to itself [their Eqs.~(9.19)--(9.20)]. With their time matrix $\tilde\gamma^0\equiv\ii\gamma^0$, $(\tilde\gamma^0)^2=-1$, and on a real trajectory in an orthonormal frame, $\widehat F=-(f+\tilde\gamma^0v)^TM\varepsilon(f-\tilde\gamma^0v)/\Pi$, where $\Pi=f_1v_2-f_2v_1$ and $\varepsilon_{12}=1$. The background equations give $\dot\Pi+3H\Pi=(M_{11}-M_{22})(f_1f_2+v_1v_2)+M_{12}(f_2^2+v_2^2-f_1^2-v_1^2)$, without explicit $m$, and with $M\varepsilon+\varepsilon M=(\Tr M)\varepsilon$,
\begin{equation}
  \widehat F=F_0+\tilde\gamma^0\Tr M,
  \qquad
  F_0=-\frac{\dot\Delta}{\Delta}-\frac{\dot\rho_{\rm SB}}{\rho_{\rm SB}}-3H,
  \qquad
  \Delta=\frac{2\Pi}{\rho_{\rm SB}},
  \label{eq:half-Fhat}
\end{equation}
with the signed $\Delta$ of \Cref{eq:half-modes-N2}. With $\Upsilon=c\,\hat\Upsilon$ and $c=\frac{\Delta}{2}(\rho_{\rm SB}/a)^{1/2}$, the scalar terms cancel, $c'/c+B_0+2aH+aF_0=0$, where $B_0=\frac a2(\dot\rho_{\rm SB}/\rho_{\rm SB}+3H)$ is the scalar background coefficient of their equation. Their hatted time derivative, defined below their Eq.~(7.43), is the ordinary derivative here because $\mathscr A_\mu=0$. Their Eqs.~(9.19)--(9.20), canonically normalized, therefore reproduce \Cref{eq:half-matrices}.

\section{Scalar mass matrix in supergravity}
\label{app:scalars}
In terms of the complex fluctuations $\mathcal Q^I=(Q^I+\ii Q^{N+I})/\sqrt2$, the mass term of \Cref{sec:scalars} is $-\cM_{I\bar J}\mathcal Q^I\bar{\mathcal Q}^{\bar J} -\frac12(\cM_{IJ}\mathcal Q^I\mathcal Q^J+\text{c.c.})$, with
\begin{align}
  \cM_{I\bar J}
  &=V_{;I\bar J}-R_{I\bar JK\bar L}\,\dot\Phi^K\dot{\bar\Phi}^{\bar L}
  -\frac{1}{a^3\MP^2}\,D_t\!\left(\frac{a^3}{H}\,\dot{\bar\Phi}_I\dot\Phi_{\bar J}\right),
  \nonumber\\
  \cM_{IJ}
  &=V_{;IJ}+R_{I\bar KJ\bar L}\,\dot{\bar\Phi}^{\bar K}\dot{\bar\Phi}^{\bar L}
  -\frac{1}{a^3\MP^2}\,D_t\!\left(\frac{a^3}{H}\,\dot{\bar\Phi}_I\dot{\bar\Phi}_J\right),
  \label{eq:sc-mass}
\end{align}
where $\dot{\bar\Phi}_I=K_{I\bar J}\dot{\bar\Phi}^{\bar J}$, $\dot\Phi_{\bar J}=K_{I\bar J}\dot\Phi^I$, $V_{;I\bar J}=\partial_I\partial_{\bar J}V$, $V_{;IJ}=\partial_I\partial_JV-\Gamma^K{}_{IJ}\partial_KV$, and
\begin{equation}
  R_{I\bar JK\bar L}
  =\partial_K\partial_{\bar L}K_{I\bar J}-K^{M\bar N}\,\partial_KK_{I\bar N}\,\partial_{\bar L}K_{M\bar J}.
  \label{eq:sc-riemann}
\end{equation}
With this sign the curvature terms of \Cref{eq:sc-mass} reproduce those of \Cref{sec:scalars}, and the hyperbolic metric $K=-3\MP^2\ln(T+\bar T)$, of constant negative curvature, has $R_{T\bar TT\bar T}=2K_{T\bar T}^2/3\MP^2$.

Since $m$ is covariantly holomorphic, $(\partial_{\bar J}-K_{\bar J}/2\MP^2)\,m=0$, and $(\partial_{\bar J}-K_{\bar J}/2\MP^2)\,m_I=K_{I\bar J}\,m/\MP^2$. The covariant Hessian of \Cref{eq:VF} is then
\begin{align}
  V_{;K\bar L}
  &=M^{(\chi)}_{KI}\,K^{I\bar J}\,\bar M^{(\chi)}_{\bar J\bar L}
  -\frac{\bar F_K\,F_{\bar L}}{\MP^2}
  +\left(\frac{|F|^2}{\MP^2}-2\mgrav^2\right)K_{K\bar L}
  -R_{K\bar LI\bar J}\,F^I\bar F^{\bar J},
  \nonumber\\
  V_{;KL}
  &=-F^I\,\cD_IM^{(\chi)}_{KL}-\bar m\,M^{(\chi)}_{KL},
  \label{eq:sc-hessian}
\end{align}
with $\bar F_K=K_{K\bar J}\bar F^{\bar J}=-\MP^2m_K$, $F_{\bar L}=K_{I\bar L}F^I$ and the totally symmetric $\cD_IM^{(\chi)}_{KL}=(\partial_I+K_I/2\MP^2)M^{(\chi)}_{KL}-\Gamma^N{}_{IK}M^{(\chi)}_{NL}-\Gamma^N{}_{IL}M^{(\chi)}_{KN}$. At critical points this reduces to Refs.~\cite{Denef:2004cf,Covi:2008ea}. Since $|F|^2/\MP^2-2\mgrav^2=V/\MP^2+\mgrav^2$, the term proportional to the metric adds $3H^2+\mgrav^2$ to every scalar mass squared during slow roll, the supergravity $\eta$ problem~\cite{Copeland:1994vg,Dine:1995kz}. Unless it is cancelled, as in no-scale or shift-symmetric models, the scalars are heavier than $\frac32H$ and lose the infrared enhancement of light spectators~\cite{Kolb:2023ydq}.

On real trajectories the real block $Q^I$ and the imaginary block $Q^{N+I}$ decouple, and in the parallel frame of \Cref{eq:sh-frame-connection} the matrix $\cM_{\rm f}$ of \Cref{eq:sc-modes} is block diagonal, with $(\cM_\pm)_{ab}=e_a{}^Ie_b{}^J(\cM_{I\bar J}\pm\cM_{IJ})$ for the real ($+$) and imaginary ($-$) blocks:
\begin{align}
  (\cM_\pm)_{ab}
  ={}&
  \left(M^2\mp m\,M\right)_{ab}\pm f_c\,(\cD_cM)_{ab}-\frac{f_af_b}{\MP^2}
  +\left(\frac{V}{\MP^2}+m^2\right)\delta_{ab}
  -R_{a\bar bc\bar d}\,f_cf_d
  \nonumber\\
  &-R_{a\bar bc\bar d}\,v_cv_d\pm R_{a\bar cb\bar d}\,v_cv_d
  +\frac{1\pm1}{2}\,\frac{2}{\MP^2}\left[(3-\epsilon)\,v_av_b+\frac{v_a\,\partial_bV+\partial_aV\,v_b}{H}\right].
  \label{eq:sc-frame-mass}
\end{align}
Here $M_{ab}$ is the fermion mass matrix of \Cref{eq:rescaled-chiralino-lagrangian}, $(\cD_cM)_{ab}$ and $R_{a\bar bc\bar d}$ are frame components, $\partial_aV=M_{ab}f_b-2m\,f_a$ and $\epsilon=|\dot\Phi|^2/(\MP^2H^2)$. The first line is the Hessian \Cref{eq:sc-hessian}. In the second, the terms quadratic in $v_a$ are the field-space curvature, and the last term, present only in the real block, comes from the metric perturbations through \Cref{eq:background-frame-identities}. Besides the data of the helicity-$\frac12$ system, $\cM_\pm$ contains the curvature and the derivative of the fermion mass tensor along the F-term. The curvature terms quadratic in $v_a$ cancel along $v_a$ in $\cM_+$, so they act on all imaginary fluctuations and on the real ones orthogonal to the trajectory.

\addcontentsline{toc}{section}{References}
\bibliographystyle{utphys}
\bibliography{references}

\end{document}